\documentclass[sigconf]{aamas}

\usepackage{balance} 

\newif\ifwithSM
\withSMtrue
\usepackage{xr-hyper}
\usepackage{footmisc}   
\ifwithSM\else\fi   
\newcommand{\smref}[1]{\ifwithSM\ref{#1}\else\ref{S-#1}\fi}

\usepackage{graphicx,caption,subcaption,booktabs,multirow,threeparttable,tabularx}
\usepackage{amsmath}

\usepackage{amssymb,amsthm}
\usepackage{makecell}
\usepackage{xcolor}
\usepackage{colortbl}
\usepackage{tikz}
\usepackage{pgfplots}
\pgfplotsset{compat=1.17}
\definecolor{suitegrey}{RGB}{242,242,242}

\definecolor{snblue}{RGB}{216, 241, 227}
\definecolor{eworange}{RGB}{249, 225, 220}
\definecolor{nagray}{RGB}{242,242,242}

\newtheorem{theorem}{Theorem}
\newtheorem{lemma}{Lemma}
\newtheorem{proposition}{Proposition}
\newtheorem{corollary}{Corollary}

\newtheorem{definition}{Definition}
\newtheorem{remark}{Remark}
\newtheorem{example}{Example}

\newcommand{\pot}{\mathrm{pot}}
\newcommand{\harm}{\mathrm{harm}}
\newcommand{\pos}{\mathrm{pos}}

\newcommand{\E}{\mathbb{E}}
\newcommand{\R}{\mathbb{R}}
\newcommand{\calV}{\mathcal{V}}
\newcommand{\calG}{\mathcal{G}}

\newcommand{\calN}{\mathcal{N}}

\newcommand{\Bin}{\mathrm{Bin}}
\newcommand{\Var}{\operatorname{Var}}
\newcommand{\Cov}{\operatorname{Cov}}

\makeatletter
\gdef\@copyrightpermission{
  \begin{minipage}{0.2\columnwidth}
   \href{https://creativecommons.org/licenses/by/4.0/}{\includegraphics[width=0.90\textwidth]{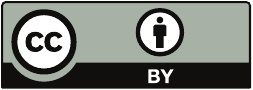}}
  \end{minipage}\hfill
  \begin{minipage}{0.8\columnwidth}
   \href{https://creativecommons.org/licenses/by/4.0/}{This work is licensed under a Creative Commons Attribution International 4.0 License.}
  \end{minipage}
  \vspace{5pt}
}
\makeatother

\setcopyright{ifaamas}
\acmConference[AAMAS 2027]{Proc.\@ of the 26th International Conference
on Autonomous Agents and Multiagent Systems (AAMAS 2027)}{3--7 May 2027}{Hanoi, Vietnam}{M.~Baldoni, F.~Fang, W.~Yeoh, N.~Yorke-Smith (eds.)}
\copyrightyear{2027}
\acmYear{2027}
\acmDOI{}
\acmISBN{}

\acmSubmissionID{200}

\submissionType{Research Paper Track}

\title[Who Pays for a Tie?]{Who Pays for a Tie? The Tie-Pattern Law of Harmonic Energy in Priority Coordination}

\author{Zhihao Lin}
\affiliation{
  \institution{The University of Osaka}
  \city{Osaka}
  \country{Japan}}
\email{zhihao.lin@ist.osaka-u.ac.jp}

\author{Lin Wu}
\affiliation{
  \institution{University of Glasgow}
  \city{Glasgow}
  \country{United Kingdom}}
\email{l.wu.1@research.gla.ac.uk}

\author{Xinyu Wang}
\affiliation{
  \institution{Hefei University of Technology}
  \city{Hefei}
  \country{China}}
\email{xinyuwang@mail.hfut.edu.cn}

\author{Yijun Lu}
\affiliation{
  \institution{Waseda University}
  \city{Tokyo}
  \country{Japan}}
\email{yijun@ruri.waseda.jp}

\author{Chongfeng Wei}
\affiliation{
  \institution{University of Glasgow}
  \city{Glasgow}
  \country{United Kingdom}}
\email{Chongfeng.Wei@glasgow.ac.uk}

\author{Yoshinobu Kawahara}
\authornote{Corresponding author.}
\affiliation{
  \institution{The University of Osaka}
  \city{Osaka}
  \country{Japan}}
\email{kawahara@ist.osaka-u.ac.jp}

\begin{abstract}
In priority-based coordination, agents claim one of $K$ priority
levels and are served in rank order, ties being broken by a protocol.
The Hodge decomposition splits such a game into a potential part, the
incentive every agent shares to claim priority, and a harmonic part,
the obstruction to any common objective.  For the linear rank-order
game on a conflict graph both parts have closed forms, but these say
how much of the game is harmonic, not where the harmonic part sits or
which design lever moves it.  We prove a tie-pattern law: with
uniformly random priorities and a tie-breaking order drawn uniformly
at random in each episode, the expected harmonic energy of each agent,
given which agents are tied, is affine in the tied pairs, and a tie
between two agents is charged $(K{-}2)/6$ to the pair if they conflict
and $(K{-}1)/6$ to every agent that conflicts with both; under a
fixed order the charge depends on each agent's position.  For every
pairwise tie rule the harmonic energy is an explicit quadratic in the
tie probabilities, minimised exactly by a fair coin on every conflict,
and every randomised tie rule makes log-linear learning settle where a
fixed order lets it wander.
Prices never change the harmonic energy, yet can remove every pure equilibrium.  The
results separate what is intrinsic to rank-order competition from
what tie-breaking can redistribute and what pricing can change.  An
eight-vehicle intersection illustrates the boundary of the abstraction: four
level-$k$ rules leave the order at every conflict unchanged and change
only how much each vehicle slows down.
\end{abstract}


\newcommand{\BibTeX}{\rm B\kern-.05em{\sc i\kern-.025em b}\kern-.08em\TeX}

\begin{document}





\maketitle


\section{Introduction}\label{sec:intro}

Many agents must pass through a shared resource one at a time:
vehicles at an unsignalised intersection~\cite{dresner2008,10021943,10173724},
robots at a corridor junction~\cite{11034721}, packets contending for a
channel~\cite{marden2012}.  A natural decentralised protocol lets each
agent announce a \emph{priority} and serves agents in decreasing order
of priority, breaking ties by a fixed rule.  Raising one's priority
moves one ahead of others, so the agents play a game, and this game is
usually assumed to be a potential game~\cite{zanardi2021,marden2012},
which guarantees that better-response learning converges.

\begin{figure}[t]\centering
\includegraphics[width=\linewidth]{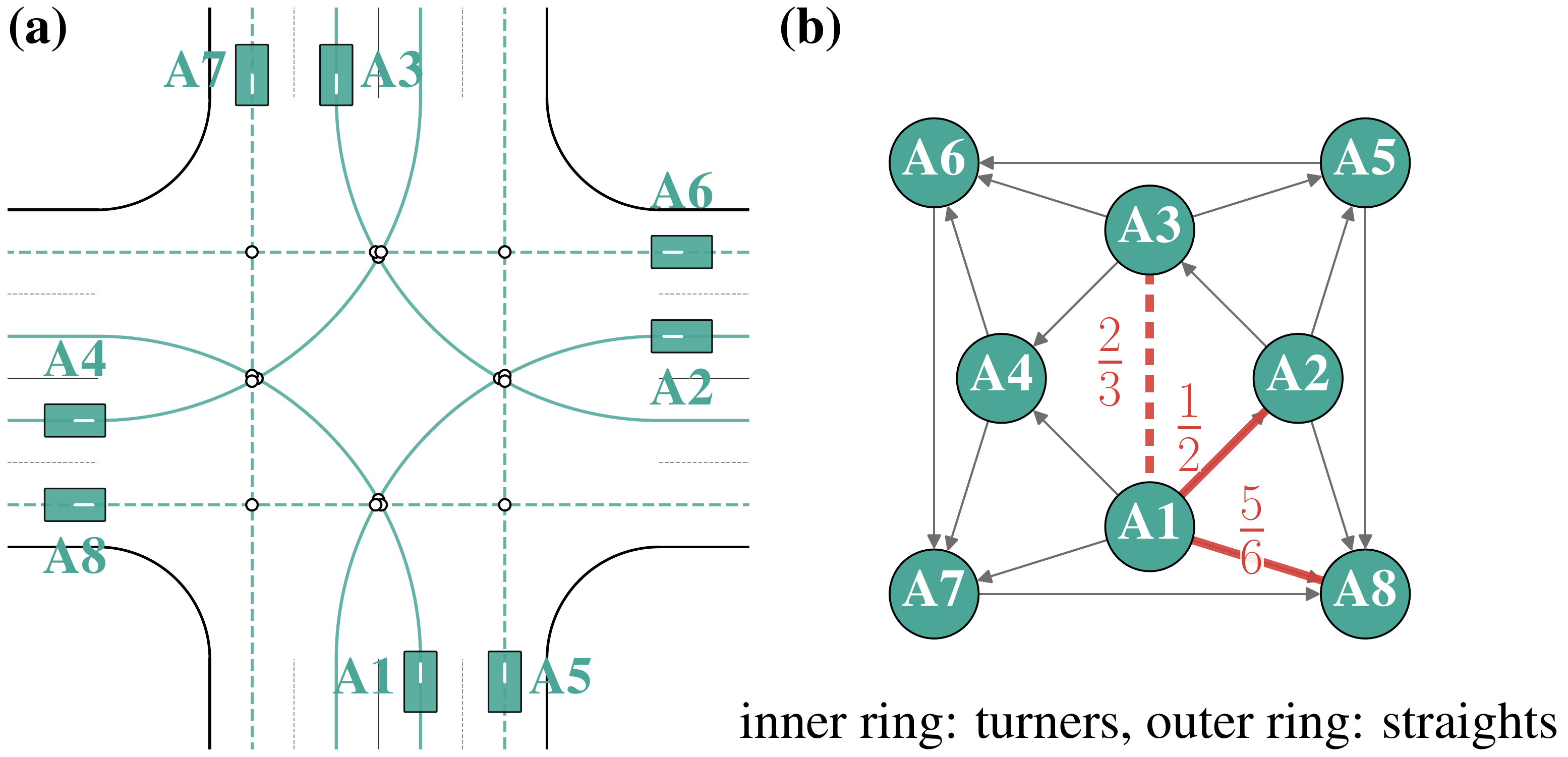}
\Description{Left: a two-lane intersection with four left-turning and
four straight vehicles and the sixteen points where their paths cross.
Right: the conflict graph of the eight vehicles with arrows from the
smaller index, and three highlighted pairs labelled with their tie
weights.}
\vspace{-5mm}
\caption{(a)~The intersection of Example~\ref{ex:intersection}:
left-turners A1--A4 (solid) and straights A5--A8 (dashed) cross at
sixteen conflict points.  (b)~Its $4$-regular conflict graph
($\rho_\pot{=}4/5$); arrows show every pure-equilibrium order
(Proposition~\ref{prop:energies}).  Red: $K{=}3$ tie weights for a
crossing turner--straight pair ($\frac56$), two nonintersecting
turners ($\frac23$, dashed), and two adjacent turners
($\frac12$).}\label{fig:intersection}
\end{figure}

The Hodge decomposition of finite games~\cite{candogan2011} replaces
this assumption by a measurement.  Every finite game splits
orthogonally into a \emph{potential} component, which admits a common
objective, and a \emph{harmonic} component, which no common objective
represents.  In a priority game the potential component is the
incentive every agent shares to claim priority, and the harmonic
component is the fact that of two conflicting agents only one can go
first.  For the linear rank-order game on a conflict graph both
components have closed forms (Section~\ref{sec:background}): the
potential share depends on the degree sequence alone, and every
conflict carries the same harmonic energy.  These closed forms say how
much of the game is harmonic.  They leave three questions open.
\emph{Where} in the game does the harmonic energy sit?  \emph{Whose}
incentives does it distort?  And which design levers, the
tie-breaking rule or a price on priority, can move it?

\paragraph{Where it sits and whom it burdens.}  Ties locate the
variation in harmonic energy, and a tie can burden third parties more
than the tied pair itself.  We prove a
tie-pattern law (Theorem~\ref{thm:pattern}): with uniformly random
priorities and a tie-breaking order drawn uniformly at random in each
episode, the expected harmonic energy of each agent, given which agents
are tied, is an exact affine function of the tied pairs, on every
conflict graph and for every number of levels $K\ge2$.  This is not
implied by the decomposition: the harmonic flow lives on
exponentially many edges of the game graph, yet conditioning on the
equality pattern collapses its squared norm to a law in adjacency and
common neighbours.  A tie between $j$ and $k$ is charged $(K{-}2)/6$ to the pair if they conflict, and
$(K{-}1)/6$ to every agent that conflicts with both, who cannot tell
which of the two will be served first.  Two agents that never meet can
therefore cost more to leave tied than two that collide
(Figure~\ref{fig:intersection}b).  The random order matters: under a fixed
order the charge depends on where each agent sits in the order, and
the law can fail (Remark~\ref{rem:fixed}).

\paragraph{What moves it.}  The tie-breaking rule moves the harmonic
energy only within fixed bounds, and a price does not move it at all.
For every rule that resolves each conflict in favour of one side with
some probability, the harmonic energy is an explicit quadratic in
these probabilities (Proposition~\ref{prop:tierule}): a fair coin on
every conflict is the unique minimiser, every deterministic rule is a
maximiser, and a fraction $(K{-}2)/(K{+}1)$ of the harmonic energy is
out of reach of any tie rule.  A price on priority leaves the harmonic
energy unchanged in every game, but it changes the equilibria: under
the index protocol no pure Nash equilibrium exists for any uniform
price in $(0,1)$ (Proposition~\ref{prop:priced}).

\paragraph{Contributions and scope.}  All results concern the linear
rank-order game on an arbitrary conflict graph with $K\ge2$ levels.
\begin{enumerate}
\item The tie-pattern law (Theorem~\ref{thm:pattern}) under uniform
  levels and a uniformly random order; its failure under a fixed
  order (Remark~\ref{rem:fixed}); each agent's expected tie charge
  (Corollary~\ref{cor:charge}).
\item The harmonic energy under every pairwise tie rule
  (Proposition~\ref{prop:tierule}), split into a protocol-invariant
  share $(K{-}2)/(K{+}1)$ and a variance across total orders
  $3/(K{+}1)$ (Remark~\ref{rem:variance}).
\item Under the index protocol, a uniform price leaves $E_\harm$
  unchanged, removes every pure equilibrium on $(0,1)$, and restores
  the all-zero profile once it reaches the largest number of
  lower-index neighbours (Proposition~\ref{prop:priced}).
\item Every randomised tie rule makes log-linear learning settle at a
  strict equilibrium, while a fixed order lets learners wander
  (Proposition~\ref{prop:settle}); at low rationality the harmonic
  energy is their entropy production~\eqref{eq:entropy}.
\end{enumerate}
An eight-vehicle intersection illustrates the setting
(Section~\ref{sec:illustration}).  Under four level-$k$ priority
assignments the order at every conflict point is the same, the
vehicles never reach a crossing together, and the assignments change
only how much each vehicle slows down.  When two crossing vehicles
are made to arrive together, the delay of the tie falls mostly on a
third vehicle that conflicts with both.

\section{Related Work}\label{sec:related}

\paragraph{Hodge decomposition and potential games.}
The Hodge decomposition of finite games~\cite{candogan2011} has been
used to analyse near-potential games~\cite{candogan2013}, to
characterise zero-sum and potential components~\cite{hwang2020strategic},
and to study learning dynamics~\cite{letcher2019,legacci2024}, where
the potential share governs convergence~\cite{bichler2025}.  The same combinatorial Hodge theory
underlies statistical ranking from pairwise
comparisons~\cite{jiang2011hodgerank}.  Potential
games~\cite{rosenthal1973,monderer1996} are the standard target of
multi-agent objective design~\cite{marden2009,marden2012}, and intersection
coordination is often modelled as one by
assumption~\cite{zanardi2021}.  Rank-order interactions are
studied as ranking games in~\cite{brandt2009ranking}.  Kalai and
Kalai~\cite{kalai2013} split a two-player game into a team game and a
zero-sum game; on a conflict graph, Lemma~\ref{lem:pairwise} recovers
the same split edge by edge.  Existing work asks how far a
game is from a potential game; we ask where that distance lies
and what moves it.

\paragraph{Tie-breaking in allocation.}
In matching and assignment, tie-breaking is known to matter: random
serial dictatorship~\cite{abdulkadiroglu1998} and the probabilistic
serial rule~\cite{bogomolnaia2001} differ in how they treat agents a
priority list cannot separate, and in school choice the tie-breaking
rule affects efficiency~\cite{erdil2008} and who is assigned
where~\cite{abdulkadiroglu2009}.  In multi-agent systems, allocation
protocols have been made game-theoretically
secure~\cite{10.5555/3709347.3743561}, and the right to move first can
itself be bid for~\cite{10.5555/3709347.3743528}.  These works measure
the effect of tie-breaking and priority on outcomes; we measure it on
the strategic structure of the game.

\paragraph{Priority-based coordination of vehicles.}
Reservation protocols for autonomous intersections go back
to~\cite{dresner2008}, conflict-point formulations assign precedence
per crossing~\cite{levin2017,xu2018}, and learning and game-theoretic
controllers coordinate mixed traffic at unsignalised
intersections~\cite{peng2021connected,JING2024104835}.  Game-theoretic
planners resolve the interaction by Nash or Stackelberg
equilibria~\cite{10021943,9781400,9214866,hang2021decision,peters2020} or by
level-$k$ and cognitive-hierarchy
reasoning~\cite{stahl1994,camerer2004,camerer2004cognitive,10094029,10927032},
also combined with tree search~\cite{TAVV6081,11130528,10.1115/1.4050042}, and break
symmetric situations by an extra rule, such as an index, a cognitive
level or a global ordering~\cite{10382432}.  In our terms such a rule is a protocol.

\section{Preliminaries}\label{sec:prelim}

This section defines the rank-order game on a conflict graph, recalls
the Hodge decomposition, and specialises it to pairwise games, giving
the energies and harmonic flow used in the rest of the paper.

\subsection{Rank-Order Games on a Conflict Graph}\label{sec:game}

Let $C=(\calV,E)$ be a finite undirected graph on the agent set
$\calV=\{0,\dots,N-1\}$, called the \emph{conflict graph}: agents
$i$ and $j$ interact only if $\{i,j\}\in E$.  Write $\calN(i)$ for the
neighbourhood of~$i$ and $d_i=|\calN(i)|$ for its degree; $P_n$,
$C_n$, $S_n$ and $K_n$ denote the path, cycle, star and complete graph
on $n$ agents, and the bull graph is a triangle with two pendant
agents.  Each agent
chooses a \emph{priority level} $s_i\in\{0,\dots,K-1\}$, $K\ge2$,
and the profile is $s=(s_0,\dots,s_{N-1})\in S:=\{0,\dots,K-1\}^N$.
Agents are served in decreasing order of priority, ties being broken
in favour of the smaller index (the \emph{index protocol}).  The
\emph{conflict position} of agent~$i$ is the number of its neighbours
served before it,
\begin{equation}\label{eq:pos}
\pos_C(i,s)=\#\big\{j\in \calN(i): s_j>s_i \text{ or } (s_j=s_i,\; j<i)\big\},
\end{equation}
and its payoff is $u_i(s)=f\big(\pos_C(i,s)\big)$ for a strictly
decreasing \emph{payoff-from-rank function}~$f$.  The \emph{linear}
game $\calG(C,K)$ has $f(r)=-r$.  Since every conflict edge adds one
unit to the position of whichever endpoint is served second,
$\sum_i\pos_C(i,s)=|E|$ for every~$s$: the total wait is conserved.

\begin{example}[intersection]\label{ex:intersection}
Four vehicles turn left from the inner lanes of a two-lane four-arm
intersection and four go straight on the outer lanes
(Figure~\ref{fig:intersection}a).  The turners form a $4$-cycle of
conflicts, so do the straights, and each turner crosses two straights:
the conflict graph is $4$-regular with $16$ edges
(Figure~\ref{fig:intersection}b).  To first order, a vehicle's delay is
proportional to the number of conflicting vehicles it lets through,
that is, to $\pos_C$.
\end{example}

\subsection{The Hodge Decomposition of a Finite Game}\label{sec:hodge}

We recall the flow representation of~\cite{candogan2011}.  The
\emph{game graph} has vertex set $S$ and an edge
$e=(i,s\to s')$ for every agent~$i$, profile~$s$, and level
$s'_i>s_i$.  The game's \emph{flow} is
$u(i,s\to s')=u_i(s'_i,s_{-i})-u_i(s)$, the \emph{gradient} of
$\phi\colon S\to\R$ is $(\delta\phi)(i,s\to s')=\phi(s')-\phi(s)$,
and every flow decomposes uniquely as
\begin{equation}\label{eq:hodge}
u=\delta\phi^\star+h,\qquad h\perp\operatorname{im}\delta,
\end{equation}
where $\delta\phi^\star$ is the orthogonal projection of~$u$ onto
$\operatorname{im}\delta$.  The game is an exact potential game iff
$h=0$.  We call $E_\pot=\|\delta\phi^\star\|^2$ and
$E_\harm=\|h\|^2$ the potential and harmonic energies (sums of squares
over the edges of the game graph), and
$\rho_\pot=E_\pot/(E_\pot+E_\harm)$ the \emph{cooperation index}.

\subsection{Pairwise Games}\label{sec:pairwise}
A game is \emph{pairwise} on~$C$ if
$u_i(s)=\gamma_i(s_i)+\sum_{j\in \calN(i)}\psi_{ij}(s_i,s_j)$.  Decompose
each kernel by the two-variable ANOVA under the uniform measure,
$\psi_{ij}(x,y)=\bar\psi_{ij}+a_{ij}(x)+b_{ij}(y)+\omega_{ij}(x,y)$,
with $a_{ij},b_{ij}$ centred and the \emph{interaction}
$\omega_{ij}$ centred in each argument; let
$\mathsf a_i:=\gamma_i-\bar\gamma_i+\sum_{j\in \calN(i)}a_{ij}$ be the
\emph{own effect} of~$i$, and split each interaction into its
symmetric and antisymmetric parts,
$\omega^\pm_{ij}(x,y)=\frac12\big(\omega_{ij}(x,y)\pm\omega_{ji}(y,x)\big)$.
Norms of functions are taken under the uniform measure.

\begin{lemma}[pairwise games~\cite{candogan2011,sandholm2010}]\label{lem:pairwise}
For a pairwise game, up to a constant,
$\phi^\star=\sum_i\mathsf a_i(s_i)+\sum_{\{i,j\}\in E}\omega^+_{ij}(s_i,s_j)$,
the harmonic flow is the flow of the payoffs
$h_i=\sum_{j\in \calN(i)}\omega^-_{ij}(s_i,s_j)$, and
\begin{equation}\label{eq:pairenergies}
\begin{aligned}
E_\pot&=K^{N+1}\Big[\sum_i\|\mathsf a_i\|^2+2\!\sum_{\{i,j\}\in E}\!\|\omega^+_{ij}\|^2\Big],\\
E_\harm&=2K^{N+1}\!\sum_{\{i,j\}\in E}\!\|\omega^-_{ij}\|^2 .
\end{aligned}
\end{equation}
\end{lemma}
A proof in our notation is in Section~\smref{sm:pairwiseproof} of the SM.

Only what an agent gains from its own level, and what two neighbours
gain reciprocally, admits a common objective; what one gains at the
other's expense does not.

\subsection{The Linear Rank-Order Game}\label{sec:background}
In a rank-order game exactly one of two conflicting agents is served
first, so $\psi_{ij}(x,y)+\psi_{ji}(y,x)\equiv-1$ and every
interaction is antisymmetric.  Lemma~\ref{lem:pairwise} then gives
the energies in closed form; we record them, with the elementary
facts about improvement paths that we use, as the starting point.

\begin{proposition}[closed form~\cite{lin2026prioritycoordinationgameshodge}]\label{prop:energies}
For $\calG(C,K)$ under the index protocol, and hence under every
protocol that is a total order of the agents, $\omega^+_{ij}\equiv0$,
$\phi^\star(s)=\frac1K\sum_id_is_i$ up to a constant, and with
$c_K:=K^{N-1}(K^2{-}1)/12$,
\begin{equation}\label{eq:main}
E_\pot=c_K\sum_id_i^2,\qquad E_\harm=c_K\sum_id_i=2c_K|E|,
\end{equation}
so $\rho_\pot=\sum_id_i^2/\sum_id_i(d_i{+}1)$, equal to $4/5$ for the
intersection. For every strictly decreasing~$f$, improving
moves raise the mover's level, improvement paths have length at most
$N(K{-}1)$, and every pure Nash equilibrium serves the smaller index
first on every conflict edge.
\end{proposition}
\begin{proof}
Here $\psi_{ij}(x,y)=-\mathbf 1[y>x]-\mathbf 1[y=x,\,j<i]$, so
$\psi_{ij}+\psi_{ji}\equiv-1$ and $\omega^+_{ij}\equiv0$.  The marginals
are $a_{ij}(x)=(x-\bar s)/K$ and $b_{ij}(y)=-(y-\bar s)/K$,
$\bar s=\frac{K-1}2$, each of squared norm $\frac{K^2-1}{12K^2}$, which
gives $\phi^\star$; and $\|\omega^-_{ij}\|^2=\Var\psi_{ij}-\|a_{ij}\|^2-\|b_{ij}\|^2
=\frac{K^2-1}{4K^2}-\frac{K^2-1}{6K^2}=\frac{K^2-1}{12K^2}$.
Lemma~\ref{lem:pairwise} gives~\eqref{eq:main}, and relabelling the
agents carries any total order to the index order.  Lowering one's
level never decreases $\pos_C$, so improving moves raise levels, at
most $K-1$ times per agent.  If $i<j$ conflict and $s_j>s_i$ in an
equilibrium, $i$ gains by raising to $s_j$ and winning the tie.
\end{proof}

In units of $2c_K$, every conflict carries one unit of harmonic energy.
The harmonic flow itself is explicit.

\begin{proposition}\label{prop:hflow}
On every edge $(i,s\to s')$ of $\calG(C,K)$ with jump
$\ell=s'_i-s_i$, $h(i,s\to s')=W-d_i\ell/K$, where $W$ is the number
of neighbours overtaken by the move: those $j$ with $s_i<s_j<s'_i$,
or $s_j=s_i$ and $j<i$, or $s_j=s'_i$ and $j>i$.
\end{proposition}
This follows directly from Proposition~\ref{prop:energies}: the total
flow is $W$, whereas its potential component is $d_i\ell/K$.
Moreover, exactly $\ell$ of the $K$ possible values of $s_j$ cause
$j$ to be overtaken, so under uniform levels
$W\sim\Bin(d_i,\ell/K)$: the potential part of a move is what it
overtakes on average, the harmonic part the deviation from it.
\section{Main Result: The Tie-Pattern Law}\label{sec:ties}

The deviation $W-d_i\ell/K$ depends on the protocol only through
neighbours that sit on the level a move starts from or jumps to, that
is, through ties.  This section shows that ties determine the expected
harmonic energy exactly, agent by agent and on every conflict graph
(Theorem~\ref{thm:pattern}), and reads off who carries it.

\begin{definition}
For an agent $i$ and profile $s$, let
$H_i(s)=\sum_{s'_i>s_i}h(i,s\allowbreak\to\allowbreak s')^2$ and $H=\sum_iH_i$, so that
$E_\harm=\sum_sH(s)$.  We write $\bar H_i$ for $H_i$ averaged over a
uniformly random total order used as the protocol, and
$\bar H=\sum_i\bar H_i$.  The \emph{tie pattern} of~$s$ is
$\tau_{jk}=\mathbf 1[s_j=s_k]$, with
$A(s)=\sum_{j<k}\tau_{jk}$ its number of tied pairs.  Further,
$e_{jk}=\mathbf 1[\{j,k\}\in E]$ and
$\kappa_{jk}=|\calN(j)\cap\calN(k)|$ denote adjacency and the number of
common neighbours, respectively.  Expectations are over levels drawn
independently and uniformly from $\{0,\dots,K-1\}$.
\end{definition}

\paragraph{What $H_i$ measures.}  Since $h=u-\delta\phi^\star$,
$H_i(s)$ is the squared error with which the Hodge potential, the best
common objective in the least-squares sense, predicts the payoff gains
of the moves available to~$i$ at~$s$.  It is the part of $i$'s
incentives that no common objective represents; it is not a measure
of delay, welfare or fairness, but it has an observable counterpart,
the entropy production of learning~\eqref{eq:entropy}.  This is the sense in
which an agent ``pays'' for harmonic energy: the more of it sits on
$i$, the less a shared objective tells about what $i$ will do.  This is
what matters for learning.  In a near-potential game, best-response,
fictitious-play and logit dynamics settle near the equilibria of the
closest potential game, within a distance that grows with the
harmonic part~\cite{candogan2013}; across games, the potential share
predicts whether learning dynamics converge~\cite{bichler2025}.  Where $H_i$ is large, the
adaptive play of~$i$ is what a shared objective fails to steer.  The
average over orders is the energy an agent experiences when the
tie-breaking order is drawn uniformly at random in each episode, or
the ex-ante energy before the order is known.  Since $H_i$ involves
only~$i$ and pairs of its neighbours (step~(1) below), it suffices that
the order of every such triple be uniform; first-come-first-served
satisfies this whenever arrival times are exchangeable and independent
of the claims.  A cyclic shift of one fixed list does not: in the
orders $abc$, $bca$, $cab$, agent $a$ precedes $b$ twice.  It redistributes the total
without changing it: $\sum_sH(s)=E_\harm$ under every total order
(Proposition~\ref{prop:energies}), hence $\sum_s\bar H(s)=E_\harm$.
Uniform levels are natural here: $E_\harm$ is itself a uniform sum
over profiles, which the law splits by tie pattern.

\begin{theorem}[tie-pattern law]\label{thm:pattern}
In the linear game $\calG(C,K)$, with levels uniform and the order
uniformly random, for every agent~$i$ and every tie pattern~$\tau$
realised by some profile,
\begin{equation}\label{eq:perplayer}
\E[\bar H_i\mid\tau]=\frac{K{-}1}6\!\!\sum_{\{j,k\}\subseteq \calN(i)}\!\!\tau_{jk}
+\frac{K{-}2}{12}\sum_{j\in \calN(i)}\tau_{ij}+\chi_i,
\end{equation}
with $\chi_i=d_i\big[K^2-K+1-(d_i-1)(K-1)\big]/(12K)$.
Summing over agents,
\begin{equation}\label{eq:pattern}
\E\big[\bar H\mid\tau\big]
  =\sum_{j<k}\Big[\tfrac{K-2}6\,e_{jk}
    +\tfrac{K-1}6\,\kappa_{jk}\Big]\tau_{jk}+\chi_C,
\end{equation}
exactly affine in the weighted tie count, with
\[
\chi_C=\tfrac{K^2-1}{12K}\textstyle\sum_id_i
  -\frac1K\big[\tfrac{K-2}6|E|+\tfrac{K-1}6\sum_i\binom{d_i}2\big].
\]
\end{theorem}

\begin{table}[t]\centering
\caption{The path $j-i-k$, $K=3$: conditional energy given the tie
pattern, by exhaustive enumeration.  Each increment is the weight of
the tied pair in~\eqref{eq:pattern}.  Shaded: the ends never meet, yet
their tie costs the most.}\label{tab:path}
\small
\begin{tabular*}{\columnwidth}{@{\extracolsep{\fill}}lcc}\toprule
tie pattern & $\E[\bar H\mid\tau]$ & increment over no tie\\\midrule
no tie & $2/3$ & --\\
$s_j=s_i$ (or $s_i=s_k$) only & $5/6$ & $+1/6$ \quad (pair conflicts)\\
\rowcolor{eworange}$s_j=s_k$ only & $1$ & $+1/3$ \quad (one common neighbour)\\
all tied & $4/3$ & $+1/6+1/6+1/3$\\
\bottomrule\end{tabular*}
\end{table}

\begin{proof}
\emph{(0) Localisation.}  By Proposition~\ref{prop:hflow}, the
harmonic flow of~$i$ depends on~$s$ and on the order only through
their restrictions to $\{i\}\cup \calN(i)$.  Given~$\tau$, the levels of
the tie classes are a uniformly random injective assignment of
$\{0,\dots,K{-}1\}$, and so is its restriction to $\{i\}\cup \calN(i)$;
hence $\E[\bar H_i\mid\tau]$ depends only on the local pattern.  Fix
$i$ and $x=s_i$.

\emph{(1) Two-body form.}  For a target $y>x$, put $\ell=y-x$,
$\bar\ell=\ell/K$, and
$I_j=\mathbf 1[x<s_j<y]+\mathbf 1[s_j=x,\,j\prec i]+\mathbf 1[s_j=y,\,i\prec j]$,
with $\prec$ the random order, so that $W=\sum_jI_j$ and
$\E I_j=\bar\ell$.  Then
$\bar H_i=\sum_{y>x}\big[\sum_j\E_\prec(I_j-\bar\ell)^2+\sum_{j\ne k}\E_\prec(I_j-\bar\ell)(I_k-\bar\ell)\big]$,
with kernels that do not depend on~$d_i$.

\emph{(2) Types and counting.}  Averaged over the levels given the
local pattern, the one-body term equals $\varpi_1^{\rm t}$ or
$\varpi_1^{\rm f}$ according to whether $j$ is tied with~$i$, and the
two-body term equals $\varpi_{\rm dist}$, $\varpi_{\rm pair}$,
$\varpi_{\rm one}$ or $\varpi_{\rm all}$ according to whether
$i,j,k$ are all distinct, $j\sim k\not\sim i$, exactly one of $j,k$
is tied with~$i$, or all three are tied.  Let $n_t$ be the number of
neighbours tied with~$i$ and $n_c$ the number of tied neighbour pairs
not involving~$i$.  Counting ordered pairs by type
(Section~\smref{sm:counting} of the SM),
\begin{align*}
\E[\bar H_i\mid\tau]
&=2(\varpi_{\rm pair}-\varpi_{\rm dist})\,n_c
 +2(\varpi_{\rm all}-2\varpi_{\rm one}+\varpi_{\rm dist})\tbinom{n_t}2\\
&\quad+\big[\varpi_1^{\rm t}-\varpi_1^{\rm f}+2(d_i{-}1)(\varpi_{\rm one}-\varpi_{\rm dist})\big]\,n_t\\
&\quad+d_i\varpi_1^{\rm f}+d_i(d_i{-}1)\varpi_{\rm dist}.
\end{align*}

\emph{(3) The constants.}  Let $\epsilon(v)$ be $1$ for $x<v<y$,
$\frac12$ for $v\in\{x,y\}$ and $0$ otherwise, $\Phi=\epsilon-\bar\ell$,
$\eta=\frac12-\bar\ell$ and $\Xi=\sum_v\Phi(v)^2$.  Then
$\E_\prec I_j=\epsilon(s_j)$ and $\sum_v\Phi(v)=0$, because
$\sum_v\epsilon(v)=\ell=K\bar\ell$; hence $\sum_{v\ne x}\Phi(v)=-\eta$.
Moreover, with $q=K-\ell$, $\Xi=(\ell{-}1)(1{-}\bar\ell)^2+2\eta^2+(q{-}1)\bar\ell^2$
and the identities $(\ell{-}1)q^2+(q{-}1)\ell^2=(K{+}2)\ell q-K^2$,
$(K{-}2\ell)^2=K^2-4\ell q$ give
$\Xi-K\eta^2=\frac{2\ell q}K-\frac{K+2}4$.  The order
indicators add a covariance $\pm\frac1{12}$ when $j$ and $k$ both
compare with~$i$, from the same or from opposite sides
(Section~\smref{sm:cov} of the SM).  Averaging over the admissible
levels (Section~\smref{sm:constants} of the SM), the two-body term is
$\eta^2+\frac1{12}$ (all tied),
$-\big(\eta^2+\frac1{12}\big)/(K{-}1)$ (one tied),
$\big(\Xi-\eta^2+\frac1{12}\big)/(K{-}1)$ ($j\sim k\not\sim i$) and
$(2\eta^2-\Xi)/\big((K{-}1)(K{-}2)\big)$ (all distinct; for $K=2$
this type has probability zero and the line does not enter); each
constant is $\frac1K\sum_{x<y}$ of its line.  Since $\eta$ and $\Xi$
depend only on~$\ell$, which occurs $K-\ell$ times,
$\sum_{x<y}\eta^2=\frac{(K-1)(K-2)}{24}$ and
$\sum_{x<y}(\Xi-K\eta^2)=\frac{K(K-1)(K-2)}{24}$, whence
\[
\varpi_{\rm one}=\varpi_{\rm dist}=-\tfrac{K-1}{12K},\quad
\varpi_{\rm pair}=\varpi_{\rm all}=\tfrac{(K-1)^2}{12K},
\]
and similarly $\varpi_1^{\rm f}=\frac{K^2-K+1}{12K}$,
$\varpi_1^{\rm t}=\frac{(2K-1)(K-1)}{12K}$.  The two coincidences
are one identity: with
$\Theta:=\sum_{x<y}\big[\Xi-K\eta^2-\frac{K-2}{12}\big]$, subtracting
the lines termwise gives
$\varpi_{\rm one}-\varpi_{\rm dist}=\Theta/\big(K(K{-}1)(K{-}2)\big)$ and
$\varpi_{\rm pair}-\varpi_{\rm all}=\Theta/\big(K(K{-}1)\big)$, and
$\Theta=\frac{K(K-1)(K-2)}{24}-\frac{K-2}{12}\binom K2=0$.  The identity
$\varpi_{\rm one}=\varpi_{\rm dist}$ removes the dependence of the
$n_t$ coefficient on $d_i$; $\varpi_{\rm pair}=\varpi_{\rm all}$
merges $\binom{n_t}2$ and $n_c$ into
$\sum_{\{j,k\}\subseteq \calN(i)}\tau_{jk}$, with coefficient
$2(\varpi_{\rm pair}-\varpi_{\rm dist})=\frac{K-1}6$; the $n_t$
coefficient is $\varpi_1^{\rm t}-\varpi_1^{\rm f}=\frac{K-2}{12}$; and
the constant is $\chi_i$.  This is~\eqref{eq:perplayer}.

\emph{(4) Summation.}  A tied pair $\{j,k\}$ contributes
$\frac{K-2}{12}$ to each of $\bar H_j,\bar H_k$ if $\{j,k\}\in E$ and
$\frac{K-1}6$ to every common neighbour, which gives~\eqref{eq:pattern}.
\end{proof}

\begin{figure}[t]\centering
\begin{tikzpicture}[x=1cm,y=1cm,
  ag/.style={circle,draw,minimum size=21pt,inner sep=0pt,font=\Large},
  tied/.style={ag,fill=eworange},
  nb/.style={ag,fill=snblue},
  lab/.style={font=\normalsize,align=center}]
 \node[tied] (j) at (0,0) {$j$};
 \node[tied] (k) at (3.6,0) {$k$};
 \node[nb] (i1) at (1.1,1.6) {$i_1$};
 \node[nb] (i2) at (2.5,1.6) {$i_2$};
 \draw[thick,dashed] (j) -- (k)
   node[midway,below=2pt,lab]{if $\{j,k\}\in E$:\ $\frac{K-2}{6}$};
 \draw (i1)--(j) (i1)--(k) (i2)--(j) (i2)--(k);
 \node[lab] at (1.8,0.36) {tie $s_j=s_k$};
 \node[lab] at (1.8,2.45) {$\frac{K-1}{6}$ to each common neighbour};
 \node[lab,anchor=west] at (4.2,1.6) {third parties:\\cannot tell\\who goes first};
 \node[lab,anchor=west] at (4.2,0) {the tied pair};
\end{tikzpicture}
\Description{A tied pair j,k with two common neighbours; the tie is
charged (K-2)/6 to the pair if they conflict and (K-1)/6 to each common
neighbour.}
\vspace{-3mm}
\caption{Where a tie is charged (Theorem~\ref{thm:pattern}).  A tie
between $j$ and $k$ costs the pair itself $\frac{K-2}6$, and only if
they conflict, but $\frac{K-1}6$ for every agent that conflicts with
both.}\label{fig:tiecost}
\end{figure}
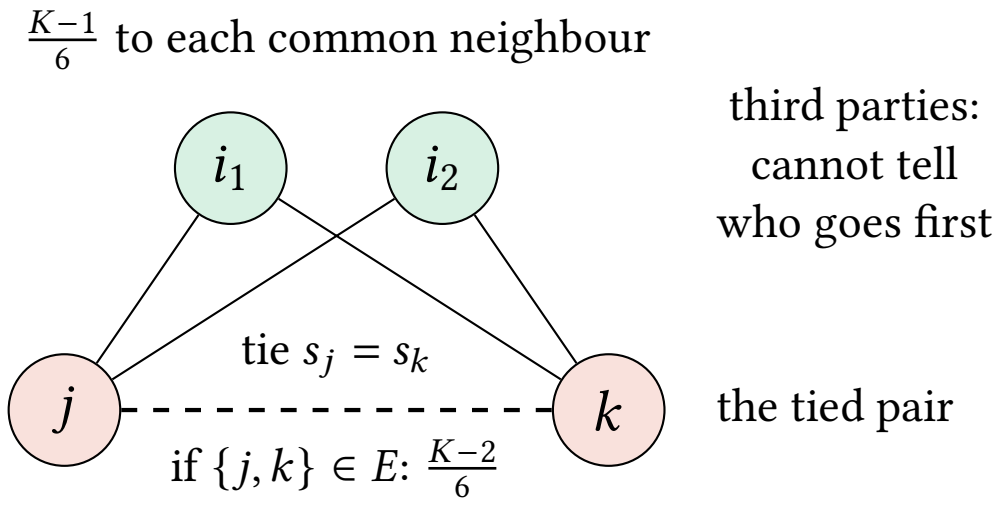

\begin{example}[a path of three]\label{ex:path}
On the path $j-i-k$ the ends never conflict and $i$ is their only
common neighbour.  For $K=3$, enumeration of all $27$ profiles and $6$
orders gives Table~\ref{tab:path}.  A tie between conflicting
neighbours adds $\frac16=\frac{K-2}6$; a tie between the ends, who
never meet, adds $\frac13=\frac{K-1}6$, all of it to $\bar H_i$.  For
$K=2$ an adjacent tie adds nothing while the tie of the ends still adds
$\frac16$: with binary priorities every tie-dependent unit of harmonic
energy is carried by a third party.
\end{example}

\begin{remark}[a fixed order]\label{rem:fixed}
The random order in Theorem~\ref{thm:pattern} cannot be dropped: under a
fixed order the charge of a tie depends on where each agent sits in
the order.  On the same path at $K=3$, with the index order $j<i<k$ the
middle agent sits \emph{between} the ends, and $\E[H\mid\tau]$ is
$\frac23$ with no tie, $\frac23$ when only the ends are tied, $\frac76$
when only $j,i$ or only $i,k$ are tied, and $\frac23$ when all three
are, which is not affine in~$\tau$.  The tie of the ends costs the
middle agent nothing, and a tie between neighbours costs $\frac12$,
all of it borne by the tied pair.  With $i$ first, on the \emph{same
side} of both ends, the tie of the ends costs it $\frac23$, twice its
averaged charge: the covariance $\pm\frac1{12}$ of step~(3), which the
random order averages out.
\end{remark}

\begin{remark}[non-uniform levels]\label{rem:nonuniform}
Uniform levels enter through step~(0): given~$\tau$, each two-body
term depends only on which of $i,j,k$ are tied, so the terms add, and
$\Theta=0$ makes the sum affine.  Without uniformity they do not add.  On the same path at $K=3$, with
level probabilities $(0.2,0.3,0.5)$, as when agents favour high claims,
the tie of the ends adds $0.245$ and a tie of neighbours $-0.067$, but
tying all three changes $\E[\bar H\mid\tau]$ by $-0.31$, where
additivity predicts $+0.11$.
\end{remark}

\paragraph{Reading the law.}  Under a random order a tie between two agents
is charged $\frac{K-2}6$ to the pair, and only if they conflict, but
$\frac{K-1}6$ to every agent that conflicts with both
(Figure~\ref{fig:tiecost}): wherever the pair has common neighbours,
the cost of a tie falls mainly on these third parties, who cannot tell
which of the two will be served first.
Counting tied conflict edges therefore does not determine the energy.
On the intersection at $K=3$ (Figure~\ref{fig:intersection}b; all
pairs in Table~\smref{tab:weights} of the supplementary material), two conflicting turners, or two
conflicting straights, share one neighbour and their tie weighs
$\frac16+\frac13=\frac12$; a turner and a straight that cross share two
and weigh $\frac56$; two vehicles that never meet share two and weigh
$\frac23$.  Averaged over orders, \emph{a tie between vehicles that
never meet costs more harmonic energy than a tie between conflicting
turners}.

\paragraph{Who pays for ties.}  Averaging the per-agent law over the
levels gives each agent's expected tie charge.

\begin{corollary}[tie charge]\label{cor:charge}
Under uniformly random levels, the expected tie-dependent part of
$\bar H_i$ in~\eqref{eq:perplayer} is
\[
T_i=\frac{d_i\,\big[(K{-}1)\,d_i-1\big]}{12K},
\qquad\text{while}\qquad
\E[\bar H_i]=\frac{d_i\,(K^2{-}1)}{12K}.
\]
\end{corollary}
\begin{proof}
Every pair of agents is tied with probability $\frac1K$, so the two
sums in~\eqref{eq:perplayer} have expectations $\binom{d_i}2/K$ and
$d_i/K$; hence $T_i=\frac{K-1}{6}\binom{d_i}{2}\frac1K+\frac{K-2}{12}\frac{d_i}K$.
Adding $\chi_i$ gives $\E[\bar H_i]$.
\end{proof}

The expected energy of an agent is linear in its degree, while its tie
charge is quadratic: each tied pair among its neighbours adds
$\frac{K-1}6$, and there are $\binom{d_i}2$ such pairs.  The intercept $\chi_i$ turns negative for large $d_i$: it
extrapolates to a tie-free neighbourhood, impossible once $d_i\ge K$, so we read
the law by its slopes, not as a split of the energy into shares.  On
the star $S_4$ at $K=3$ the hub has half of the degree sum but carries
five sixths of the tie charge.  The ties
worth breaking first are therefore those among the neighbours of the
agents with the most conflicts.

\paragraph{Who pays under learning.}  What harmonic energy means for
behaviour can be measured.  In log-linear learning with
rationality~$\theta$ (a uniformly chosen agent revises its level with
logit probabilities~\cite{blume1993}), the entropy production
$\sigma_\theta$ of the stationary chain measures how irreversibly the
agents keep revising their claims around cycles; it vanishes exactly
when the game is a potential game.  As $\theta\to0$ the stationary flux
on every edge of the game graph is $\theta h/(NK^{N+1})+O(\theta^2)$,
the divergence-free part of the flow, and the affinity is
$\theta h+O(\theta^2)$, so
\begin{equation}\label{eq:entropy}
\sigma_\theta=\theta^2E_\harm/(NK^{N+1})+O(\theta^3)
\end{equation}
for every protocol~\cite{lin2026prioritycoordinationgameshodge}: at low rationality the harmonic energy is the rate
at which learners renegotiate.  On up to 46 conflict graphs
($N\le8$, $K\le4$) we computed the exact stationary law,
averaged over tie-breaking orders, and regressed
each agent's entropy production on its tie pattern as
in~\eqref{eq:perplayer}.  In these experiments, for
$\theta\le1$ and $K\ge3$, a tie raised the entropy production of each
common neighbour by more than that of the tied pair together in
$80$--$100\%$ of the graphs.  For $\theta\ge2$ learning moves ties to the
top level, where a tie lowers the entropy production of its common
neighbours, and the third party paid more than the pair in at most
$35\%$ of the graphs (Section~\smref{sm:learning} of the SM).  A fair coin always
gave less entropy production than total orders on average, as
\eqref{eq:entropy} and Proposition~\ref{prop:tierule} predict; at high
rationality what matters is instead whether ties are randomised at all
(Proposition~\ref{prop:settle}).

\begin{corollary}[complete graph]\label{cor:law}
On $K_N$ with the index protocol,
$\E\big[H\mid A=a\big]=\alpha\,a+\beta$ with
$\alpha=\frac{(K-1)N-K}6$ and
$\beta=\frac{N(N-1)[K^2+K-1-(K-1)N]}{12K}$.
\end{corollary}
This follows from~\eqref{eq:pattern} (Section~\smref{sm:corlaw} of the SM).

\begin{figure}[t]\centering
\includegraphics[width=0.95\linewidth]{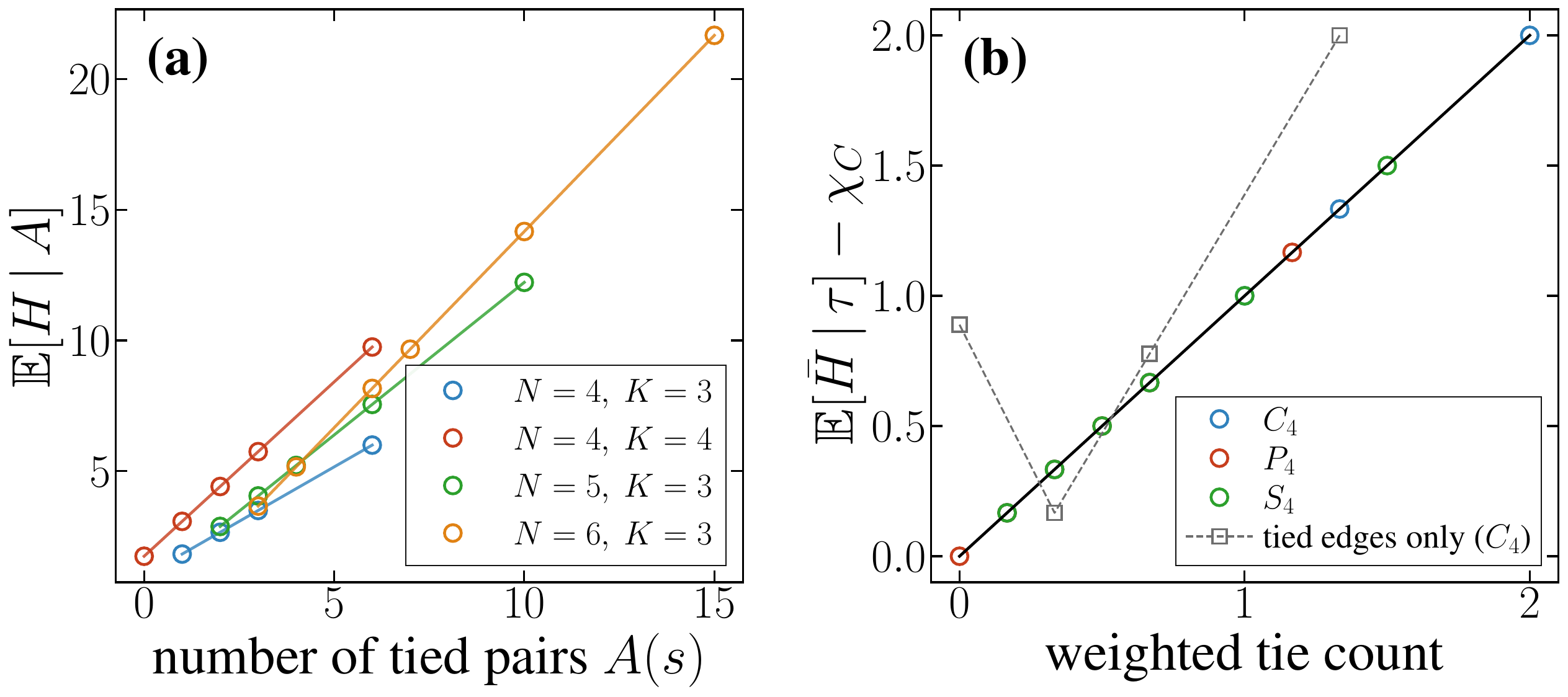}
\Description{Harmonic energy versus ambiguity on complete and
non-complete conflict graphs with affine law overlays.}
\vspace{-4mm}
\caption{Tie-pattern law against exhaustive enumeration.
(a)~Complete graph: $\E[H\mid A]$ (points) vs.\ the affine law of
Corollary~\ref{cor:law} (lines).
(b)~$C_4$, $P_4$, $S_4$, $K{=}3$: $\E[\bar H\mid\tau]-\chi_C$ against
the weighted tie count of~\eqref{eq:pattern} lies on the unit line;
conditioning only on the number $m$ of tied conflict edges ($C_4$,
grey, plotted at $m(K{-}1)/6$) is not affine.}\label{fig:law}
\end{figure}

The slope $\alpha$ is the harmonic cost of one more tied pair; with
$\E[A]=\binom N2/K$ the energy per conflict is $(K^2{-}1)/(6K)$,
independent of~$N$.  Figure~\ref{fig:law} compares the law with
exhaustive enumeration.

\section{Tie Rules and Prices}\label{sec:levers}

This section turns to the two levers a designer controls: the rule
that resolves ties and a price on priority.  The tie rule moves the
harmonic energy only between explicit bounds
(Proposition~\ref{prop:tierule}); a price does not move it at all, but
changes which pure equilibria exist (Proposition~\ref{prop:priced}).
We allow any tie rule that resolves each conflict on its own.

\begin{proposition}[pairwise tie rules]\label{prop:tierule}
Suppose that on every conflict edge $\{i,j\}$ a tie is resolved in
favour of~$j$ with probability $p_{ij}=1-p_{ji}$, independently of
everything else, and payoffs of the linear game are taken in
expectation.  Then $E_\pot=c_K\sum_id_i^2$ for every choice of the
$p_{ij}$, and
\begin{equation}\label{eq:tierule}
E_\harm=\frac{2c_K}{K+1}\sum_{\{i,j\}\in E}\Big[(K-2)+12\big(p_{ij}-\tfrac12\big)^2\Big].
\end{equation}
Hence $\frac{K-2}{K+1}\,2c_K|E|\le E_\harm\le2c_K|E|$: the lower bound is
attained exactly when every tie is a fair coin, the upper bound by
every deterministic rule, transitive or cyclic.
\end{proposition}
\begin{proof}
Now $\psi_{ij}(x,y)=-\mathbf 1[y>x]-p_{ij}\mathbf 1[y=x]
=\psi^\circ(x,y)-(p_{ij}-\frac12)\mathbf 1[x=y]$, with $\psi^\circ$ the
fair-coin kernel.  The tie indicator has constant marginals, so the
marginals, the own effects and $E_\pot$ do not depend on~$p$
(Lemma~\ref{lem:pairwise}, Proposition~\ref{prop:energies}).  Its
interaction $t(x,y)=\mathbf 1[x=y]-\frac1K$ is symmetric, with
$\|t\|^2=\frac{K-1}{K^2}$, and enters $\omega_{ij}$ with coefficient
$-(p_{ij}-\frac12)$ and $\omega_{ji}$ with $+(p_{ij}-\frac12)$; so
$\omega^+_{ij}\equiv0$ still and
$\omega^-_{ij}=\omega^{\circ-}-(p_{ij}-\frac12)\,t$.  Since
$\psi^\circ(x,x)=-\frac12$ equals its mean and the marginals cancel on
the diagonal, $\omega^{\circ-}$ vanishes on the diagonal and is
orthogonal to~$t$.  Hence
$\|\omega^-_{ij}\|^2=\|\omega^{\circ-}\|^2+(p_{ij}-\frac12)^2\frac{K-1}{K^2}$,
with $\|\omega^{\circ-}\|^2=\Var\psi^\circ-\|a\|^2-\|b\|^2
=\frac{K-1}{4K}-\frac{K^2-1}{6K^2}=\frac{(K-1)(K-2)}{12K^2}$.
Apply~\eqref{eq:pairenergies}, with
$2K^{N+1}\frac{K-1}{12K^2}=\frac{2c_K}{K+1}$.
\end{proof}

A total order of the agents is the deterministic case $p_{ij}\in\{0,1\}$,
which recovers $E_\harm=2c_K|E|$; the fair coin gives the most familiar
special case.

\begin{corollary}[random tie-breaking]\label{cor:randtie}
If every tie is broken by a fair coin, $E_\pot$ is unchanged and
$E_\harm$ is multiplied by $(K{-}2)/(K{+}1)$ relative to any total
order.  The game is then an exact potential game if and only if $K=2$.
\end{corollary}

What creates the harmonic component is the antisymmetry of the
comparison, $\psi_{ij}+\psi_{ji}\equiv-1$: only one of two conflicting
agents can go first.  A deterministic protocol adds to it the
resolution of ties, which is why randomising removes everything at
$K=2$, where every tie is a coin flip, and only part of it for
$K\ge3$.  Redrawing the order uniformly in each episode is the
practical analogue; a round-robin rotation of one list is not, since
it does not give each tied pair equal chances.
The split can be stated exactly.

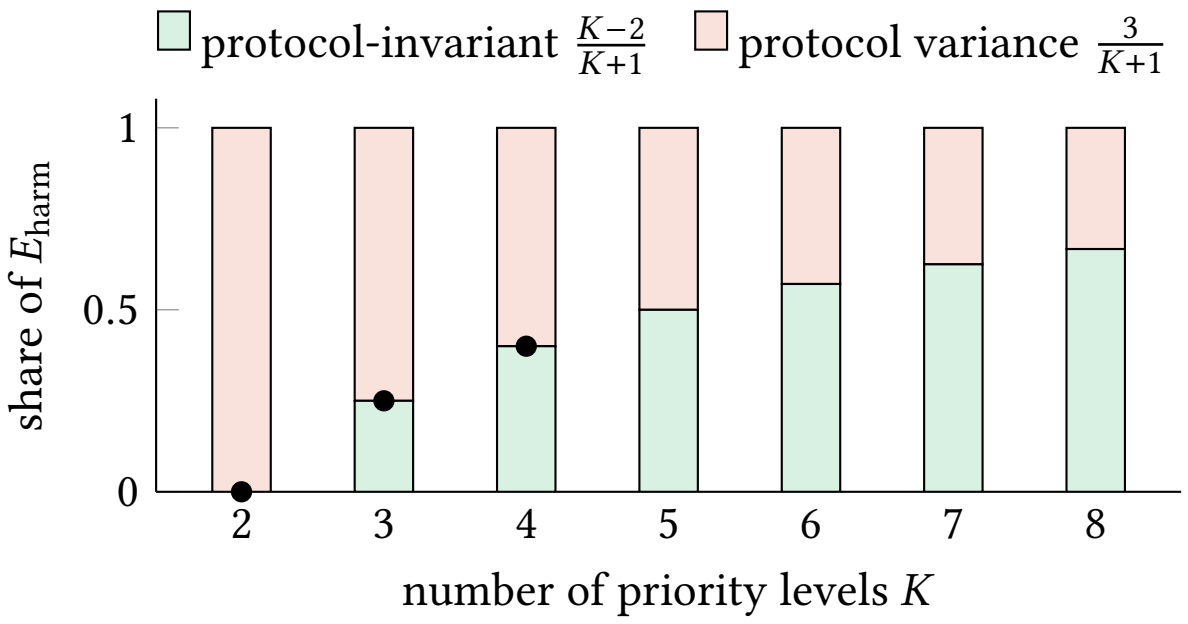
\begin{figure}[t]\centering
\begin{tikzpicture}
\begin{axis}[ybar stacked, bar width=11pt, scale only axis,
  width=0.8\linewidth, height=2.6cm, ymin=0, ymax=1.08, xmin=1.4, xmax=8.6,
  xtick={2,...,8}, xlabel={number of priority levels $K$},
  ylabel={share of $E_\harm$}, ylabel style={font=\normalsize},
  xlabel style={font=\normalsize}, ticklabel style={font=\normalsize},
  legend style={font=\normalsize, at={(0.5,1.03)}, anchor=south,
  legend columns=2, draw=none, /tikz/every even column/.append
  style={column sep=6pt}},
  axis lines*=left, ytick={0,0.5,1}]
\addplot[fill=snblue, draw=black] coordinates
  {(2,0) (3,0.25) (4,0.4) (5,0.5) (6,0.571) (7,0.625) (8,0.667)};
\addlegendentry{protocol-invariant $\frac{K-2}{K+1}$}
\addplot[fill=eworange, draw=black] coordinates
  {(2,1) (3,0.75) (4,0.6) (5,0.5) (6,0.429) (7,0.375) (8,0.333)};
\addlegendentry{protocol variance $\frac{3}{K+1}$}
\end{axis}
\begin{axis}[scale only axis, width=0.8\linewidth, height=2.6cm, ymin=0, ymax=1.08,
  xmin=1.4, xmax=8.6, axis lines=none]
\addplot[only marks, mark=*, mark size=1.8pt] coordinates
  {(2,0) (3,0.25) (4,0.4)};
\end{axis}
\end{tikzpicture}
\Description{Stacked bars over K from 2 to 8 splitting the harmonic
energy into a protocol-invariant share (K-2)/(K+1) and a protocol
variance share 3/(K+1); dots mark the exact enumeration at K=2,3,4.}
\vspace{-4mm}
\caption{The harmonic energy split by Remark~\ref{rem:variance}: the
part no pairwise tie rule can touch (only one of two agents goes first) and
the variance across deterministic protocols (who wins the ties).
Dots: the invariant share by exhaustive enumeration, identical on the
path, $C_4$, $K_4$ and the bull graph.}\label{fig:variance}
\end{figure}

\begin{remark}[protocol variance]\label{rem:variance}
Let $h_\sigma$ be the harmonic flow of the game whose protocol is the
total order~$\sigma$ of the agents.  By
Proposition~\ref{prop:energies}, $\|h_\sigma\|^2=E_\harm$ for every
$\sigma$.  A uniformly random $\sigma$ serves each of two tied agents
first with probability $\frac12$, so the average of the payoffs over
$\sigma$ is the payoff of Corollary~\ref{cor:randtie}; since the
Hodge projection is linear, the average $\bar h$ of the $h_\sigma$ is
its harmonic flow.  Orthogonality then gives
\[
E_\harm=\|\bar h\|^2+\E_\sigma\|h_\sigma-\bar h\|^2,\qquad
\frac{\E_\sigma\|h_\sigma-\bar h\|^2}{E_\harm}=\frac{3}{K+1}.
\]
The harmonic energy of a priority game is thus the sum of a part that
no pairwise tie rule can touch (Proposition~\ref{prop:tierule}), a
fraction $\frac{K-2}{K+1}$ that reflects that only one of two agents
can go first, and a part that is variance across protocols, a fraction
$\frac3{K+1}$ that reflects who wins the ties
(Figure~\ref{fig:variance}).  At $K=2$ it is all variance; at
$K=3$, three quarters; for large~$K$, ties are rare and the variance
vanishes.
\end{remark}

\paragraph{Randomised ties settle learning.}  The conservation
$\sum_i\pos_C=|E|$ means that no tie rule changes the total wait; what
it changes is who waits and how predictably.  Under a deterministic
rule the loser of a tie can lower its claim at no cost, and so can the
winner once its rival has dropped.  On the path $1-2-3$ at $K=2$ under
the index protocol, from $(1,1,1)$ agent~$3$ loses to~$2$ at either
level and drops, $(1,1,0)$; agent~$2$ now beats~$3$ and loses to~$1$
at either level and drops, $(1,0,0)$; agent~$3$ beats~$2$ by raising,
$(1,0,1)$; and agent~$2$ raises back.  Two of the four moves have zero
gain, so Proposition~\ref{prop:energies} does not exclude the cycle,
and logit learners take such moves.

\begin{proposition}[randomised ties settle learning]\label{prop:settle}
In the linear game with every agent in some conflict, let every tie on
$\{i,j\}\in E$ be resolved in favour of~$j$ with probability
$p_{ij}\in(0,1)$, payoffs taken in expectation.  Then the all-top
profile $s^\top=(K{-}1,\dots,K{-}1)$ is a strict Nash equilibrium and
the unique stochastically stable state of log-linear learning.  Under
the index protocol $s^\top$ is not strict.
\end{proposition}
\begin{proof}
With $q_{ji}=p_{ij}$ the probability that $j$ wins a tie against~$i$,
$\pos_C(i,s)=\sum_{j\in\calN(i)}\big(\mathbf 1[s_j>s_i]+q_{ji}\mathbf
1[s_j=s_i]\big)$.  Raising $s_i$ lowers the term of every neighbour on
or between the two levels and leaves the others unchanged, so $K{-}1$
is always a best response.  At $s^\top$ every neighbour is tied
with~$i$, and any lower level raises $i$'s position from
$\sum_jq_{ji}<d_i$ to~$d_i$, so $s^\top$ is strict.  From any profile,
moving the agents to $K{-}1$ one at a time is a best-response path
into~$s^\top$, which is absorbing; so $s^\top$ is the unique recurrent
class of the best-response dynamics, and it contains the stochastically
stable states of log-linear
learning~\cite{young1993evolution,alosferrer2010logit}.  Under the index
protocol the highest-index agent with a neighbour loses every tie at
$s^\top$ and can lower its claim at no cost.
\end{proof}

Settling needs only that no tie has a certain winner; among randomised
rules the fair coin also minimises $E_\harm$
(Proposition~\ref{prop:tierule}) and hence, by~\eqref{eq:entropy}, the
renegotiation at low rationality.  Under the index protocol, by
contrast, near full rationality learners keep wandering through all
profiles on every graph we enumerated, the intersection included
(Section~\smref{sm:settle} of the SM).

The second lever is a price on priority.

\begin{remark}[prices and the harmonic energy]\label{rem:prices}
A price $\gamma_i(s_i)$ on the levels adds to the flow the gradient of
$\sum_i\gamma_i$, so it changes $\phi^\star$ and $E_\pot$ but never~$h$;
this holds in every finite game~\cite{candogan2011}.  What prices can
change is behaviour.
\end{remark}

\begin{figure}[t]\centering
\includegraphics[width=0.95\linewidth]{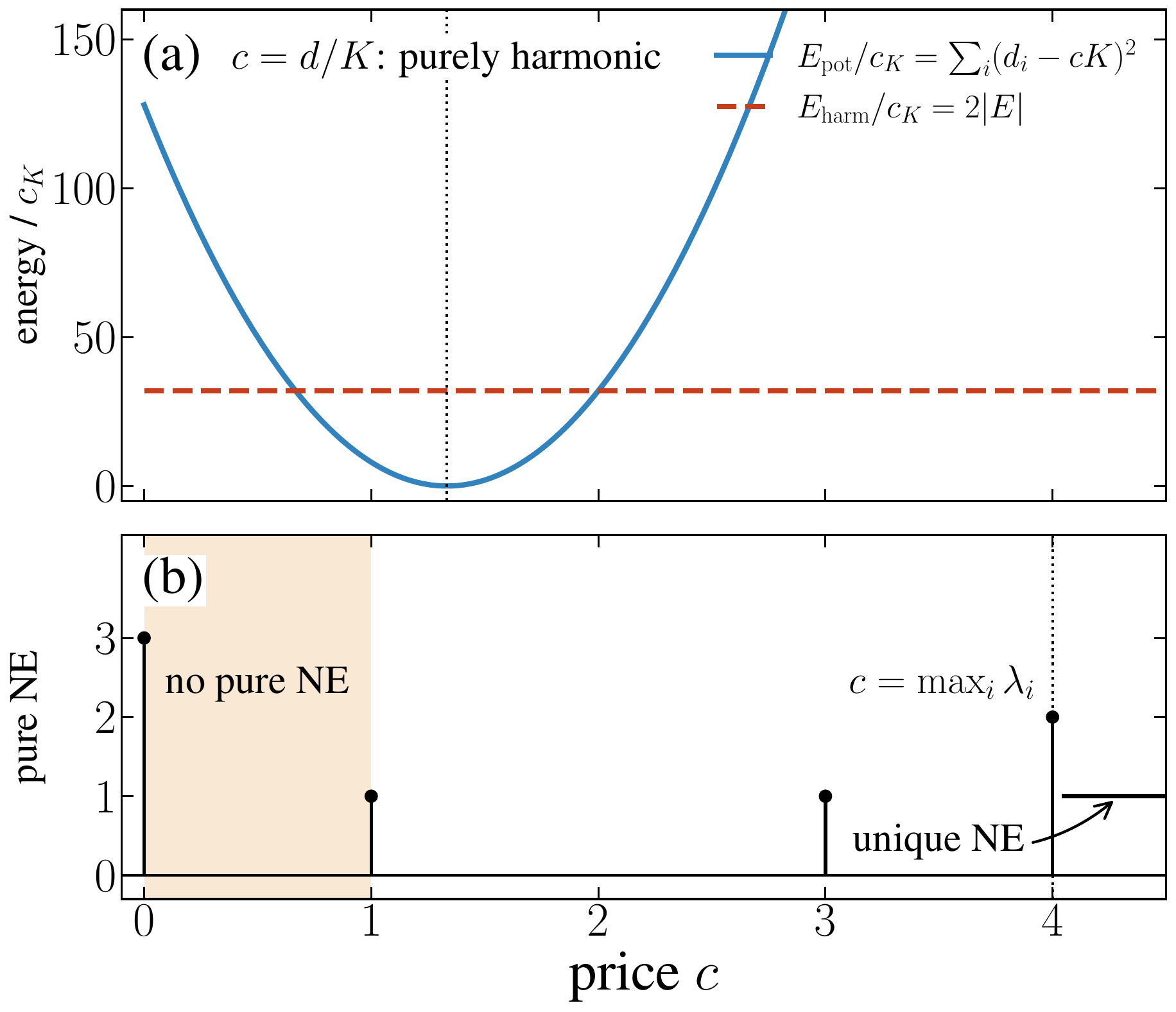}
\Description{Potential energy as a parabola in the price and constant
harmonic energy; number of pure Nash equilibria against the price.}
\vspace{-4mm}
\caption{Priced priorities on the intersection ($K{=}3$).
(a)~Potential and harmonic energy against the price~$c$: the price
moves the potential energy through zero at $c=d/K$ while the harmonic
energy does not move (Proposition~\ref{prop:priced}(a), confirmed by
least-squares Hodge projection).
(b)~Number of pure Nash equilibria, by exhaustive enumeration: none
on $(0,1)$, and at least one from $c=\max_i\lambda_i=4$
on.}\label{fig:pricing}
\end{figure}

\begin{proposition}[priced priorities]\label{prop:priced}
Let $u_i(s)=-\pos_C(i,s)-c\,s_i$ with $c>0$ under the index protocol,
and let $\lambda_i$ be the number of neighbours of~$i$ with a smaller
index.
\begin{enumerate}
\item[(a)] $E_\harm=2c_K|E|$ and $E_\pot=c_K\sum_i(d_i-cK)^2$; with
agent-specific prices $c_i$ in place of~$c$,
$E_\pot=c_K\sum_i(d_i-c_iK)^2$, which vanishes at $c_i=d_i/K$.  On a
$d$-regular graph the game is purely harmonic at $c=d/K$, where the
marginal price equals the marginal expected benefit, and uniform
mixing is then a Nash equilibrium.
\item[(b)] If $0<c<1$ and $E\neq\emptyset$, there is no pure Nash
equilibrium.
\item[(c)] The all-zero profile is a Nash equilibrium iff
$c\ge\max_i\lambda_i$.
\end{enumerate}
\end{proposition}

The proof is in Section~\smref{sm:pricedproof} of the SM; part~(b)
is specific to the index protocol (Section~\smref{sm:cyclic}).

On the intersection (Figure~\ref{fig:pricing}) the potential share is
$\rho_\pot(c)=(4-3c)^2/\big((4-3c)^2+4\big)$ by
Proposition~\ref{prop:priced}(a): it falls from $4/5$ at $c=0$ to
exactly $0$ at $c=d/K=4/3$ and rises to $0.96$ at $c=4.5$, while the
projected harmonic energy is constant to machine precision.  Pure equilibria number three at $c=0$, none on
$(0,1)$, and reappear at $c=1$, $c=3$ and for every $c\ge4$.  Pricing thus changes behaviour while leaving the harmonic energy
fixed, and neither energy predicts whether pure equilibria exist.

\section{Illustration: An Eight-Vehicle Intersection}\label{sec:illustration}

We illustrate the setting on the eight-vehicle intersection of
Example~\ref{ex:intersection}, coordinated by a receding-horizon
optimal-control planner in which vehicles best-respond along a
level-$k$ hierarchy: higher levels plan later, against lower-level
plans (model and limits in Section~\smref{sm:fourrules} of the SM); no
vehicle is told an order. The planner does not play the rank-order game, and the
experiment does not test Theorem~\ref{thm:pattern}; it shows what a
priority rule does in a physical system, and where the abstraction of
Section~\ref{sec:game} holds.  Two
configurations differ only in which axis group receives the higher
level: Config~A ($\mathbf{k}=[2,1,\ldots]$, south--north priority) and
Config~B ($\mathbf{k}=[1,2,\ldots]$, east--west priority)
(Figure~\ref{fig:snapshots}, Table~\ref{tab:swap}; all snapshots
and velocity profiles in Figures~\smref{sm:fig:snap}
and~\smref{sm:fig:velo} of the SM); two further rules put every vehicle at level~$1$
or at level~$2$.\footnote{\label{fn:videos}See supplementary
material for videos and additional results.}

\begin{table}[t]\centering
\caption{Four level-$k$ rules on the intersection: delay per vehicle
(s; exit from the conflict zone minus free-flow time), total delay,
time when the last vehicle leaves ($T$, s) and minimum distance
between vehicles ($d_{\min}$, m).  All rules give the same order at
all sixteen conflicts, every vehicle passes first at two of its four
conflicts ($\pos_C=2$), and there is no collision.  Shaded: cells
exchanged by Configs~A and~B.}\label{tab:swap}
\footnotesize\setlength{\tabcolsep}{1.6pt}
\begin{tabular*}{\columnwidth}{@{\extracolsep{\fill}}lccccccccccc}
\toprule
\multirow{2}{*}{Rule} & \multicolumn{4}{c}{Turners} & \multicolumn{4}{c}{Straights}
& \multirow{2}{*}{Total} & \multirow{2}{*}{$T$} & \multirow{2}{*}{$d_{\min}$}\\
\cmidrule(lr){2-5}\cmidrule(lr){6-9}
& A1 & A2 & A3 & A4 & A5 & A6 & A7 & A8 & & & \\\midrule
All $k{=}1$ & .90 & .90 & .90 & .90 & .65 & .65 & .65 & .65 & 6.2 & 9.38 & 3.75\\
All $k{=}2$ & 1.17 & 1.17 & 1.17 & 1.17 & .62 & .62 & .62 & .62 & 7.1 & 9.52 & 3.59\\
A $[2,1,\ldots]$ & \cellcolor{snblue}1.03 & \cellcolor{eworange}1.25 & \cellcolor{snblue}1.03 & \cellcolor{eworange}1.25 & \cellcolor{eworange}.74 & \cellcolor{snblue}.69 & \cellcolor{eworange}.74 & \cellcolor{snblue}.69 & 7.4 & 9.65 & 3.65\\
B $[1,2,\ldots]$ & \cellcolor{eworange}1.25 & \cellcolor{snblue}1.03 & \cellcolor{eworange}1.25 & \cellcolor{snblue}1.03 & \cellcolor{snblue}.69 & \cellcolor{eworange}.74 & \cellcolor{snblue}.69 & \cellcolor{eworange}.74 & 7.4 & 9.65 & 3.65\\
\bottomrule\end{tabular*}
\end{table}

The turners (A1, A3 against A2, A4) and the straights exchange their
delays exactly between Configs~A and~B (Table~\ref{tab:swap}): the axis swap is an
automorphism of the conflict graph, so the two configurations are
mirror images.  A fixed rule charges whoever yields, and swapping the
rule swaps who that is; between these mirror images it does not change
how much is waited, and the velocity envelope is the same in both configurations, only its
owner changes.\textsuperscript{\footref{fn:videos}}

\paragraph{The rule never meets a tie.}  Across all four rules the order
at each of the sixteen conflict points is the same, and every vehicle yields at exactly two of its four conflicts,
so $\sum_i\pos_C=|E|$ exactly as in the game
(Table~\ref{tab:swap}).  A rule decides only ties
(by~\eqref{eq:pos}), and here no two vehicles reach their crossing
together: in free flow every pair arrives at least $0.62$\,s apart.
The rule therefore changes who slows down, not who goes first.  What
the rules do change lies below the
resolution of $\pos_C$, in how much each vehicle decelerates.  Equal
positions do not mean equal delays: with $\pos_C=2$ for every vehicle,
the turners wait $1.4$ to $1.9$ times as long as the straights and do
almost all of the braking (Table~\smref{sm:tab:stats} in the
supplementary material), so delay proportional to $\pos_C$
(Example~\ref{ex:intersection}) counts how many vehicles one lets
through, not how sharply one must slow down to do so.  The total delay ranges from $6.2$\,s
(all at level~$1$, every turner delayed alike) to $7.4$\,s (Configs~A
and~B, which share it exactly), so the conservation of waiting holds
for the order the game describes, not for the decelerations the
planner chooses.  The realised precedence is moreover cyclic: the four
turners yield around a directed cycle (A1 before A2 before A3 before
A4 before A1), and so do the four straights.  It is therefore induced
by no total order of the vehicles; it agrees with the equilibrium
order of Figure~\ref{fig:intersection}b on only eight of the sixteen
conflicts.

\begin{figure}[t]\centering
\setlength{\tabcolsep}{0pt}\renewcommand{\arraystretch}{0}
\begin{tabular}{@{}cc@{}}
\includegraphics[width=0.46\columnwidth]{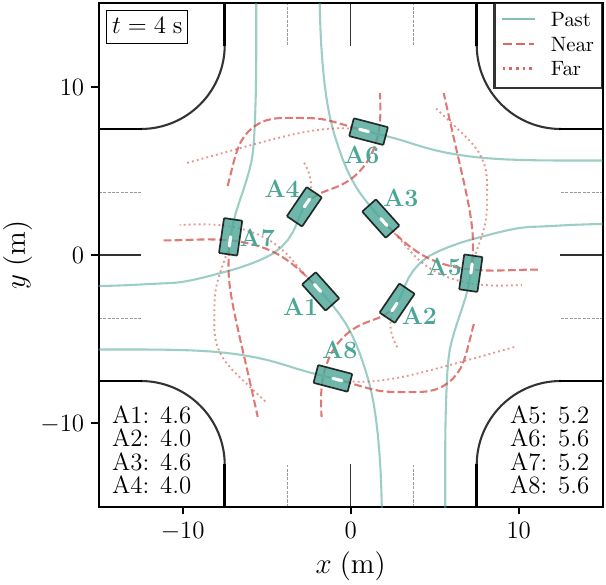} &
\includegraphics[width=0.46\columnwidth]{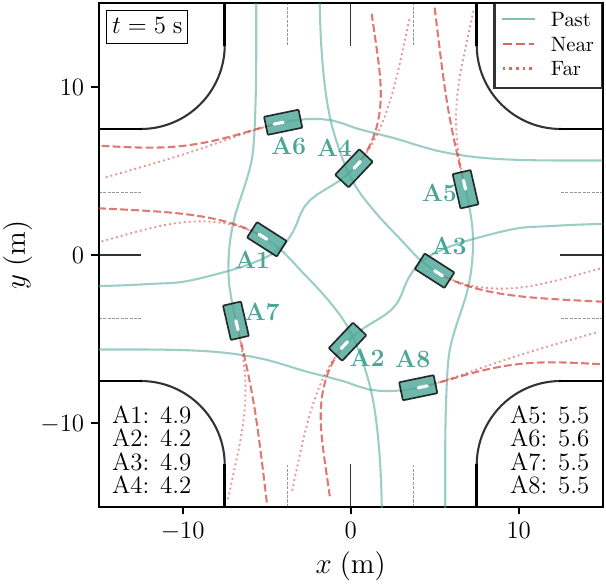}\\
\includegraphics[width=0.46\columnwidth]{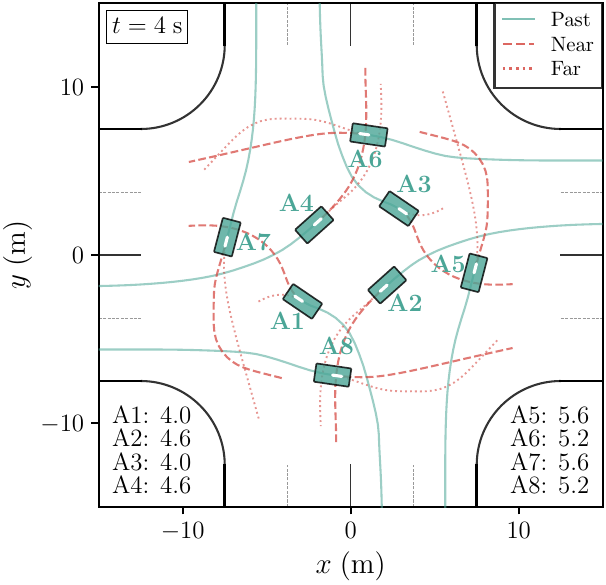} &
\includegraphics[width=0.46\columnwidth]{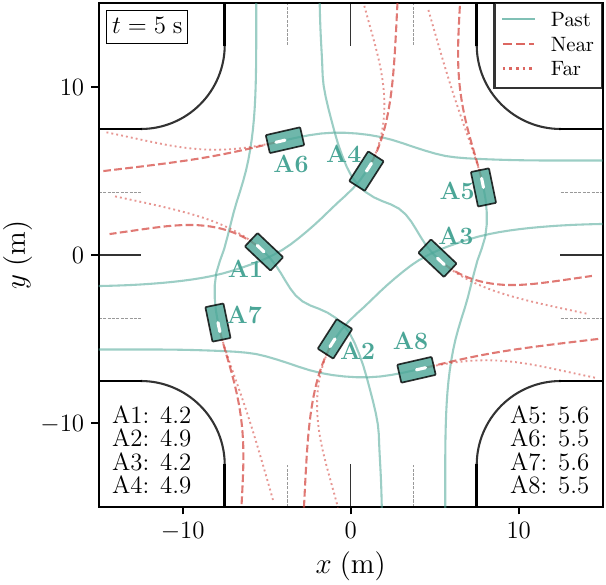}
\end{tabular}
\Description{Four snapshots of the eight-vehicle intersection at t=4 s
and t=5 s under Config A (top) and Config B (bottom).}
\caption{Config~A (top) and Config~B (bottom) at $t=4$ and $5$\,s:
mirror images under the axis swap, with the same order at every
conflict point.}\label{fig:snapshots}
\end{figure}

\begin{table}[t]\centering
\caption{A tie made physical: A1 delayed so that it reaches its
crossing with A8 together with A8 (a crossing turner--straight pair,
weight $\frac56$; common neighbours A2 and A7).  Delay (s) over five
offsets of A1, total delay (s) and runs that deadlocked.  ``To A1'':
A1 at level~$2$, the others at level~$1$.  Shaded: who pays for the
tie.}\label{tab:tie}
\footnotesize\setlength{\tabcolsep}{2pt}
\begin{tabular*}{\columnwidth}{@{\extracolsep{\fill}}lcccccc}
\toprule
& \multicolumn{2}{c}{tied pair} & \multicolumn{2}{c}{third parties} & & \\
\cmidrule(lr){2-3}\cmidrule(lr){4-5}
Tie & A1 & A8 & A2 & A7 & Total & stuck\\\midrule
none (baseline) & .83 & .70 & .83 & .70 & 6.2 & --\\
left unbroken & .8--1.2 & 1.1--1.6 & \cellcolor{eworange}3.9--4.4 & .91--.94 & 10.0--11.3 & 1/5\\
to A1 & .7--.9 & 1.2--1.8 & \cellcolor{eworange}1.9--4.0 & .86--.94 & 8.0--10.4 & 1/5\\
to A8 & \cellcolor{eworange}1.3--2.5 & \cellcolor{eworange}1.4--3.1 & .8--2.2 & .94--.96 & 7.8--12.0 & 0/5\\
\bottomrule\end{tabular*}
\end{table}

\paragraph{A tie made physical.}  To see what a tie does, we moved A1
back by $4.9$--$5.4$\,m, so that in free flow it reaches its crossing
with A8 at the same time as A8, all other pairs staying at least
$0.48$\,s apart (Table~\ref{tab:tie}; setting in
Section~\smref{sm:tiearrival} of the SM).  Left unbroken, with all vehicles at
level~$1$, the tie raises the delay of the common neighbour A2 from
$0.83$\,s to $3.9$--$4.4$\,s, while each tied vehicle loses at most
$0.9$\,s: the third party pays, as Theorem~\ref{thm:pattern} says of
the game, although the planner does not play it.  Breaking the tie
lowers the median total delay from $10.3$\,s to $8.7$\,s (to~A1) and
$8.2$\,s (to~A8), and whom it is given to decides who pays: given to
A1, A2 still yields to both; given to A8, the cost returns to the pair
in four of five runs.  Deadlocked runs (A2 and A3 at a standstill) are left out
of the ranges.

\paragraph{Verification.} The code in the supplementary material
checks the tie-pattern law, Corollary~\ref{cor:charge}, the examples
and remarks of Section~\ref{sec:ties}, Remark~\ref{rem:variance} and the
constants of the proof in exact arithmetic over all profiles and orders,
and Proposition~\ref{prop:tierule} by least-squares Hodge projection
(Section~\smref{sm:code} of the SM).  No proof relies on these
computations or on the simulations.

\section{Discussion}\label{sec:discussion}

\paragraph{Three design rules.}
\emph{Break the expensive ties first.}  Expensive here means in
harmonic energy, not in delay; the weights of~\eqref{eq:pattern} depend
only on the conflict graph, so where only some agents can be separated,
by distinct priorities or by staggered arrivals, the pairs with many
common neighbours come first, whether or not they conflict.  On the
intersection at $K=3$ the eight crossing pairs, at $\frac56$ each, carry
more than a third of the tie-dependent harmonic energy on fewer than a
third of the pairs.
\emph{Randomise, do not search.}  Every deterministic rule, transitive
or cyclic, carries the maximal harmonic energy
(Proposition~\ref{prop:tierule}), and a fixed order lets learners
wander (Proposition~\ref{prop:settle}); a uniformly random order removes the
variance $3/(K{+}1)$ between total orders (Remark~\ref{rem:variance})
and shares the cost of a tie as Theorem~\ref{thm:pattern} describes.
\emph{Do not price for fairness.}  A price moves the potential share
anywhere in $[0,1)$ around a fixed harmonic part and may destroy all
pure equilibria (Proposition~\ref{prop:priced}); it shapes the
incentive to claim priority, not who is charged when two claims
collide.

\paragraph{What the abstraction leaves out.}  The law and
Proposition~\ref{prop:tierule} concern the linear payoff; for a
nonlinear~$f$ the interactions are no longer pairwise and the charge of
a tie may spread to agents two conflicts away.  The law is ex-ante;
under learned level distributions the terms no longer add
(Remark~\ref{rem:nonuniform}), and a law for them is open.  Finally, a priority game
serves agents in a total order, whereas at an intersection each
crossing has its own precedence; on ours the precedences are
consistent with no ranking, and the planner conserves the order count
but not the delay (Section~\ref{sec:illustration}).  Conservation of
the total wait belongs to the abstraction.

\section{Conclusion}\label{sec:conclusion}

The tie-pattern law locates the harmonic part of a priority game
exactly on every conflict graph: under a uniformly random tie-breaking
order a tie is charged mostly to the common neighbours of the tied
pair, so the weights tell a designer which ties to break first.  A fair
coin uniquely minimises the harmonic energy, any randomised tie rule
lets learning settle, and prices never move the energy.  On an
eight-vehicle intersection a tie made physical was paid mostly by a
third vehicle, and the realised precedence was cyclic; precedence
decided crossing by crossing is the natural next object of study.


\begin{acks}
This work was supported in part by the Japan Society for the Promotion
of Science (JSPS) through the JSPS Postdoctoral Fellowship for Research
in Japan (Fellow ID P26385), in part by JSPS KAKENHI Grant Number
JP26H02498, and in part by the Japan Science and Technology Agency (JST)
Moonshot R\&D Program under Grant No.~JPMJMS263K.
\end{acks}



\balance
\bibliographystyle{ACM-Reference-Format} 
\bibliography{sample}


\begin{thebibliography}{46}


\ifx \showCODEN    \undefined \def \showCODEN     #1{\unskip}     \fi
\ifx \showISBNx    \undefined \def \showISBNx     #1{\unskip}     \fi
\ifx \showISBNxiii \undefined \def \showISBNxiii  #1{\unskip}     \fi
\ifx \showISSN     \undefined \def \showISSN      #1{\unskip}     \fi
\ifx \showLCCN     \undefined \def \showLCCN      #1{\unskip}     \fi
\ifx \shownote     \undefined \def \shownote      #1{#1}          \fi
\ifx \showarticletitle \undefined \def \showarticletitle #1{#1}   \fi
\ifx \showURL      \undefined \def \showURL       {\relax}        \fi
\providecommand\bibfield[2]{#2}
\providecommand\bibinfo[2]{#2}
\providecommand\natexlab[1]{#1}
\providecommand\showeprint[2][]{arXiv:#2}

\bibitem[Abdulkadiro{\u{g}}lu et~al\mbox{.}(2009)]%
        {abdulkadiroglu2009}
\bibfield{author}{\bibinfo{person}{Atila Abdulkadiro{\u{g}}lu},
  \bibinfo{person}{Parag~A. Pathak}, {and} \bibinfo{person}{Alvin~E. Roth}.}
  \bibinfo{year}{2009}\natexlab{}.
\newblock \showarticletitle{Strategy-Proofness versus Efficiency in Matching
  with Indifferences: Redesigning the {NYC} High School Match}.
\newblock \bibinfo{journal}{\emph{American Economic Review}}
  \bibinfo{volume}{99}, \bibinfo{number}{5} (\bibinfo{year}{2009}),
  \bibinfo{pages}{1954--1978}.
\newblock


\bibitem[Abdulkadiro{\u{g}}lu and S{\"o}nmez(1998)]%
        {abdulkadiroglu1998}
\bibfield{author}{\bibinfo{person}{Atila Abdulkadiro{\u{g}}lu} {and}
  \bibinfo{person}{Tayfun S{\"o}nmez}.} \bibinfo{year}{1998}\natexlab{}.
\newblock \showarticletitle{Random Serial Dictatorship and the Core from Random
  Endowments in House Allocation Problems}.
\newblock \bibinfo{journal}{\emph{Econometrica}} \bibinfo{volume}{66},
  \bibinfo{number}{3} (\bibinfo{year}{1998}), \bibinfo{pages}{689--701}.
\newblock


\bibitem[Al{\'o}s-Ferrer and Netzer(2010)]%
        {alosferrer2010logit}
\bibfield{author}{\bibinfo{person}{Carlos Al{\'o}s-Ferrer} {and}
  \bibinfo{person}{Nick Netzer}.} \bibinfo{year}{2010}\natexlab{}.
\newblock \showarticletitle{The Logit-Response Dynamics}.
\newblock \bibinfo{journal}{\emph{Games and Economic Behavior}}
  \bibinfo{volume}{68}, \bibinfo{number}{2} (\bibinfo{year}{2010}),
  \bibinfo{pages}{413--427}.
\newblock


\bibitem[Avni et~al\mbox{.}(2025)]%
        {10.5555/3709347.3743528}
\bibfield{author}{\bibinfo{person}{Guy Avni}, \bibinfo{person}{Martin
  Kure\v{c}ka}, \bibinfo{person}{Kaushik Mallik}, \bibinfo{person}{Petr
  Novotn\'{y}}, {and} \bibinfo{person}{Suman Sadhukhan}.}
  \bibinfo{year}{2025}\natexlab{}.
\newblock \showarticletitle{Bidding Games on Markov Decision Processes with
  Quantitative Reachability Objectives}. In
  \bibinfo{booktitle}{\emph{Proceedings of the 24th International Conference on
  Autonomous Agents and Multiagent Systems}} (Detroit, MI, USA)
  \emph{(\bibinfo{series}{AAMAS '25})}. \bibinfo{publisher}{International
  Foundation for Autonomous Agents and Multiagent Systems},
  \bibinfo{address}{Richland, SC}, \bibinfo{pages}{161–169}.
\newblock
\showISBNx{9798400714269}


\bibitem[Bichler et~al\mbox{.}(2025)]%
        {bichler2025}
\bibfield{author}{\bibinfo{person}{Martin Bichler}, \bibinfo{person}{Davide
  Legacci}, \bibinfo{person}{Panayotis Mertikopoulos},
  \bibinfo{person}{Matthias Oberlechner}, {and} \bibinfo{person}{Bary
  Pradelski}.} \bibinfo{year}{2025}\natexlab{}.
\newblock \bibinfo{title}{Characterizing the Convergence of Game Dynamics via
  Potentialness}.
\newblock \bibinfo{howpublished}{Transactions on Machine Learning Research}.
\newblock
\urldef\tempurl%
\url{https://openreview.net/forum?id=Is9APiPg4V}
\showURL{%
\tempurl}


\bibitem[Blume(1993)]%
        {blume1993}
\bibfield{author}{\bibinfo{person}{Lawrence~E. Blume}.}
  \bibinfo{year}{1993}\natexlab{}.
\newblock \showarticletitle{The Statistical Mechanics of Strategic
  Interaction}.
\newblock \bibinfo{journal}{\emph{Games and Economic Behavior}}
  \bibinfo{volume}{5}, \bibinfo{number}{3} (\bibinfo{year}{1993}),
  \bibinfo{pages}{387--424}.
\newblock


\bibitem[Bogomolnaia and Moulin(2001)]%
        {bogomolnaia2001}
\bibfield{author}{\bibinfo{person}{Anna Bogomolnaia} {and}
  \bibinfo{person}{Herv{\'e} Moulin}.} \bibinfo{year}{2001}\natexlab{}.
\newblock \showarticletitle{A New Solution to the Random Assignment Problem}.
\newblock \bibinfo{journal}{\emph{Journal of Economic Theory}}
  \bibinfo{volume}{100}, \bibinfo{number}{2} (\bibinfo{year}{2001}),
  \bibinfo{pages}{295--328}.
\newblock


\bibitem[Brandt et~al\mbox{.}(2009)]%
        {brandt2009ranking}
\bibfield{author}{\bibinfo{person}{Felix Brandt}, \bibinfo{person}{Felix
  Fischer}, \bibinfo{person}{Paul Harrenstein}, {and} \bibinfo{person}{Yoav
  Shoham}.} \bibinfo{year}{2009}\natexlab{}.
\newblock \showarticletitle{Ranking games}.
\newblock \bibinfo{journal}{\emph{Artificial Intelligence}}
  \bibinfo{volume}{173}, \bibinfo{number}{2} (\bibinfo{year}{2009}),
  \bibinfo{pages}{221--239}.
\newblock


\bibitem[Camerer(2003)]%
        {camerer2004}
\bibfield{author}{\bibinfo{person}{Colin~F. Camerer}.}
  \bibinfo{year}{2003}\natexlab{}.
\newblock \bibinfo{booktitle}{\emph{Behavioral Game Theory: Experiments in
  Strategic Interaction}}.
\newblock \bibinfo{publisher}{Princeton University Press},
  \bibinfo{address}{Princeton, NJ}.
\newblock


\bibitem[Camerer et~al\mbox{.}(2004)]%
        {camerer2004cognitive}
\bibfield{author}{\bibinfo{person}{Colin~F Camerer}, \bibinfo{person}{Teck-Hua
  Ho}, {and} \bibinfo{person}{Juin-Kuan Chong}.}
  \bibinfo{year}{2004}\natexlab{}.
\newblock \showarticletitle{A cognitive hierarchy model of games}.
\newblock \bibinfo{journal}{\emph{The quarterly journal of economics}}
  \bibinfo{volume}{119}, \bibinfo{number}{3} (\bibinfo{year}{2004}),
  \bibinfo{pages}{861--898}.
\newblock


\bibitem[Candogan et~al\mbox{.}(2011)]%
        {candogan2011}
\bibfield{author}{\bibinfo{person}{Ozan Candogan}, \bibinfo{person}{Ishai
  Menache}, \bibinfo{person}{Asuman Ozdaglar}, {and} \bibinfo{person}{Pablo~A
  Parrilo}.} \bibinfo{year}{2011}\natexlab{}.
\newblock \showarticletitle{Flows and decompositions of games: Harmonic and
  potential games}.
\newblock \bibinfo{journal}{\emph{Mathematics of Operations Research}}
  \bibinfo{volume}{36}, \bibinfo{number}{3} (\bibinfo{year}{2011}),
  \bibinfo{pages}{474--503}.
\newblock


\bibitem[Candogan et~al\mbox{.}(2013)]%
        {candogan2013}
\bibfield{author}{\bibinfo{person}{Ozan Candogan}, \bibinfo{person}{Asuman
  Ozdaglar}, {and} \bibinfo{person}{Pablo~A Parrilo}.}
  \bibinfo{year}{2013}\natexlab{}.
\newblock \showarticletitle{Dynamics in near-potential games}.
\newblock \bibinfo{journal}{\emph{Games and Economic Behavior}}
  \bibinfo{volume}{82} (\bibinfo{year}{2013}), \bibinfo{pages}{66--90}.
\newblock


\bibitem[Chan et~al\mbox{.}(2025)]%
        {10.5555/3709347.3743561}
\bibfield{author}{\bibinfo{person}{T-H.~Hubert Chan}, \bibinfo{person}{Qipeng
  Kuang}, {and} \bibinfo{person}{Quan Xue}.} \bibinfo{year}{2025}\natexlab{}.
\newblock \showarticletitle{Game-Theoretically Secure Distributed Protocols for
  Fair Allocation in Coalitional Games}. In
  \bibinfo{booktitle}{\emph{Proceedings of the 24th International Conference on
  Autonomous Agents and Multiagent Systems}} (Detroit, MI, USA)
  \emph{(\bibinfo{series}{AAMAS '25})}. \bibinfo{publisher}{International
  Foundation for Autonomous Agents and Multiagent Systems},
  \bibinfo{address}{Richland, SC}, \bibinfo{pages}{463–471}.
\newblock
\showISBNx{9798400714269}


\bibitem[Dang et~al\mbox{.}(2025)]%
        {10927032}
\bibfield{author}{\bibinfo{person}{Meiting Dang}, \bibinfo{person}{Dezong
  Zhao}, \bibinfo{person}{Yafei Wang}, {and} \bibinfo{person}{Chongfeng Wei}.}
  \bibinfo{year}{2025}\natexlab{}.
\newblock \showarticletitle{Dynamic Game-Theoretical Decision-Making Framework
  for Vehicle-Pedestrian Interaction With Human Bounded Rationality}.
\newblock \bibinfo{journal}{\emph{IEEE Transactions on Intelligent
  Transportation Systems}} \bibinfo{volume}{26}, \bibinfo{number}{7}
  (\bibinfo{year}{2025}), \bibinfo{pages}{10822--10833}.
\newblock
\href{https://doi.org/10.1109/TITS.2025.3548699}{doi:\nolinkurl{10.1109/TITS.2025.3548699}}


\bibitem[Dresner and Stone(2008)]%
        {dresner2008}
\bibfield{author}{\bibinfo{person}{Kurt Dresner} {and} \bibinfo{person}{Peter
  Stone}.} \bibinfo{year}{2008}\natexlab{}.
\newblock \showarticletitle{A multiagent approach to autonomous intersection
  management}.
\newblock \bibinfo{journal}{\emph{Journal of artificial intelligence research}}
   \bibinfo{volume}{31} (\bibinfo{year}{2008}), \bibinfo{pages}{591--656}.
\newblock


\bibitem[Erdil and Ergin(2008)]%
        {erdil2008}
\bibfield{author}{\bibinfo{person}{Aytek Erdil} {and} \bibinfo{person}{Haluk
  Ergin}.} \bibinfo{year}{2008}\natexlab{}.
\newblock \showarticletitle{What's the Matter with Tie-Breaking? Improving
  Efficiency in School Choice}.
\newblock \bibinfo{journal}{\emph{American Economic Review}}
  \bibinfo{volume}{98}, \bibinfo{number}{3} (\bibinfo{year}{2008}),
  \bibinfo{pages}{669--689}.
\newblock


\bibitem[Hang et~al\mbox{.}(2022)]%
        {9781400}
\bibfield{author}{\bibinfo{person}{Peng Hang}, \bibinfo{person}{Chao Huang},
  \bibinfo{person}{Zhongxu Hu}, {and} \bibinfo{person}{Chen Lv}.}
  \bibinfo{year}{2022}\natexlab{}.
\newblock \showarticletitle{Driving Conflict Resolution of Autonomous Vehicles
  at Unsignalized Intersections: A Differential Game Approach}.
\newblock \bibinfo{journal}{\emph{IEEE/ASME Trans. Mechatron.}}
  \bibinfo{volume}{27}, \bibinfo{number}{6} (\bibinfo{year}{2022}),
  \bibinfo{pages}{5136--5146}.
\newblock
\href{https://doi.org/10.1109/TMECH.2022.3174273}{doi:\nolinkurl{10.1109/TMECH.2022.3174273}}


\bibitem[Hang et~al\mbox{.}(2021)]%
        {hang2021decision}
\bibfield{author}{\bibinfo{person}{Peng Hang}, \bibinfo{person}{Chao Huang},
  \bibinfo{person}{Zhongxu Hu}, \bibinfo{person}{Yang Xing}, {and}
  \bibinfo{person}{Chen Lv}.} \bibinfo{year}{2021}\natexlab{}.
\newblock \showarticletitle{Decision making of connected automated vehicles at
  an unsignalized roundabout considering personalized driving behaviours}.
\newblock \bibinfo{journal}{\emph{IEEE Trans. Veh. Technol.}}
  \bibinfo{volume}{70}, \bibinfo{number}{5} (\bibinfo{year}{2021}),
  \bibinfo{pages}{4051--4064}.
\newblock


\bibitem[Hwang and Rey-Bellet(2020)]%
        {hwang2020strategic}
\bibfield{author}{\bibinfo{person}{Sung-Ha Hwang} {and} \bibinfo{person}{Luc
  Rey-Bellet}.} \bibinfo{year}{2020}\natexlab{}.
\newblock \showarticletitle{Strategic Decompositions of Normal Form Games:
  Zero-Sum Games and Potential Games}.
\newblock \bibinfo{journal}{\emph{Games and Economic Behavior}}
  \bibinfo{volume}{122} (\bibinfo{year}{2020}), \bibinfo{pages}{370--390}.
\newblock


\bibitem[Jiang et~al\mbox{.}(2011)]%
        {jiang2011hodgerank}
\bibfield{author}{\bibinfo{person}{Xiaoye Jiang}, \bibinfo{person}{Lek-Heng
  Lim}, \bibinfo{person}{Yuan Yao}, {and} \bibinfo{person}{Yinyu Ye}.}
  \bibinfo{year}{2011}\natexlab{}.
\newblock \showarticletitle{Statistical Ranking and Combinatorial {Hodge}
  Theory}.
\newblock \bibinfo{journal}{\emph{Mathematical Programming}}
  \bibinfo{volume}{127}, \bibinfo{number}{1} (\bibinfo{year}{2011}),
  \bibinfo{pages}{203--244}.
\newblock


\bibitem[Jing et~al\mbox{.}(2024)]%
        {JING2024104835}
\bibfield{author}{\bibinfo{person}{Dian Jing}, \bibinfo{person}{Enjian Yao},
  {and} \bibinfo{person}{Rongsheng Chen}.} \bibinfo{year}{2024}\natexlab{}.
\newblock \showarticletitle{Decentralized human-like control strategy of
  mixed-flow multi-vehicle interactions at uncontrolled intersections: A
  game-theoretic approach}.
\newblock \bibinfo{journal}{\emph{Transp. Res. Part C Emerg. Technol.}}
  \bibinfo{volume}{167} (\bibinfo{year}{2024}), \bibinfo{pages}{104835}.
\newblock
\showISSN{0968-090X}


\bibitem[Kalai and Kalai(2013)]%
        {kalai2013}
\bibfield{author}{\bibinfo{person}{Adam Kalai} {and} \bibinfo{person}{Ehud
  Kalai}.} \bibinfo{year}{2013}\natexlab{}.
\newblock \showarticletitle{Cooperation in Strategic Games Revisited}.
\newblock \bibinfo{journal}{\emph{The Quarterly Journal of Economics}}
  \bibinfo{volume}{128}, \bibinfo{number}{2} (\bibinfo{year}{2013}),
  \bibinfo{pages}{917--966}.
\newblock


\bibitem[Karimi et~al\mbox{.}(2023)]%
        {10094029}
\bibfield{author}{\bibinfo{person}{Shahab Karimi}, \bibinfo{person}{Arash
  Karimi}, {and} \bibinfo{person}{Ardalan Vahidi}.}
  \bibinfo{year}{2023}\natexlab{}.
\newblock \showarticletitle{Level-$K$ Reasoning, Deep Reinforcement Learning,
  and Monte Carlo Decision Process for Fast and Safe Automated Lane Change and
  Speed Management}.
\newblock \bibinfo{journal}{\emph{IEEE Trans. on Intell. Veh.}}
  \bibinfo{volume}{8}, \bibinfo{number}{6} (\bibinfo{year}{2023}),
  \bibinfo{pages}{3556--3571}.
\newblock


\bibitem[Karimi and Vahidi(2021)]%
        {10.1115/1.4050042}
\bibfield{author}{\bibinfo{person}{S. Karimi} {and} \bibinfo{person}{A.
  Vahidi}.} \bibinfo{year}{2021}\natexlab{}.
\newblock \showarticletitle{Monte Carlo Tree Search and Cognitive Hierarchy
  Theory for Interactive-Behavior Prediction in Fast Trajectory Planning and
  Automated Lane Change}.
\newblock \bibinfo{journal}{\emph{ASME J. Auton. Veh. Syst.}}
  \bibinfo{volume}{1}, \bibinfo{number}{1} (\bibinfo{year}{2021}),
  \bibinfo{pages}{011008}.
\newblock
\href{https://doi.org/10.1115/1.4050042}{doi:\nolinkurl{10.1115/1.4050042}}


\bibitem[Legacci et~al\mbox{.}(2024)]%
        {legacci2024}
\bibfield{author}{\bibinfo{person}{Davide Legacci}, \bibinfo{person}{Panayotis
  Mertikopoulos}, {and} \bibinfo{person}{Bary Pradelski}.}
  \bibinfo{year}{2024}\natexlab{}.
\newblock \showarticletitle{A Geometric Decomposition of Finite Games:
  Convergence vs. Recurrence under Exponential Weights}. In
  \bibinfo{booktitle}{\emph{Proceedings of the 41st International Conference on
  Machine Learning}} \emph{(\bibinfo{series}{Proceedings of Machine Learning
  Research}, Vol.~\bibinfo{volume}{235})}. \bibinfo{publisher}{PMLR},
  \bibinfo{address}{Vienna, Austria}, \bibinfo{pages}{27137--27173}.
\newblock


\bibitem[Letcher et~al\mbox{.}(2019)]%
        {letcher2019}
\bibfield{author}{\bibinfo{person}{Alistair Letcher}, \bibinfo{person}{David
  Balduzzi}, \bibinfo{person}{S{\'e}bastien Racaniere}, \bibinfo{person}{James
  Martens}, \bibinfo{person}{Jakob Foerster}, \bibinfo{person}{Karl Tuyls},
  {and} \bibinfo{person}{Thore Graepel}.} \bibinfo{year}{2019}\natexlab{}.
\newblock \showarticletitle{Differentiable game mechanics}.
\newblock \bibinfo{journal}{\emph{Journal of Machine Learning Research}}
  \bibinfo{volume}{20}, \bibinfo{number}{84} (\bibinfo{year}{2019}),
  \bibinfo{pages}{1--40}.
\newblock


\bibitem[Levin and Rey(2017)]%
        {levin2017}
\bibfield{author}{\bibinfo{person}{Michael~W Levin} {and}
  \bibinfo{person}{David Rey}.} \bibinfo{year}{2017}\natexlab{}.
\newblock \showarticletitle{Conflict-point formulation of intersection control
  for autonomous vehicles}.
\newblock \bibinfo{journal}{\emph{Transportation Research Part C: Emerging
  Technologies}}  \bibinfo{volume}{85} (\bibinfo{year}{2017}),
  \bibinfo{pages}{528--547}.
\newblock


\bibitem[Li et~al\mbox{.}(2024)]%
        {10382432}
\bibfield{author}{\bibinfo{person}{D. Li}, \bibinfo{person}{J. Zhang}, {and}
  \bibinfo{person}{G. Liu}.} \bibinfo{year}{2024}\natexlab{}.
\newblock \showarticletitle{Autonomous Driving Decision Algorithm for Complex
  Multi-Vehicle Interactions: An Efficient Approach Based on Global Sorting and
  Local Gaming}.
\newblock \bibinfo{journal}{\emph{IEEE Trans. Intell. Transp. Syst.}}
  \bibinfo{volume}{25}, \bibinfo{number}{7} (\bibinfo{year}{2024}),
  \bibinfo{pages}{6927--6937}.
\newblock
\href{https://doi.org/10.1109/TITS.2023.3346048}{doi:\nolinkurl{10.1109/TITS.2023.3346048}}


\bibitem[Li et~al\mbox{.}(2022)]%
        {9214866}
\bibfield{author}{\bibinfo{person}{Nan Li}, \bibinfo{person}{Yu Yao},
  \bibinfo{person}{Ilya Kolmanovsky}, \bibinfo{person}{Ella Atkins}, {and}
  \bibinfo{person}{Anouck~R. Girard}.} \bibinfo{year}{2022}\natexlab{}.
\newblock \showarticletitle{Game-Theoretic Modeling of Multi-Vehicle
  Interactions at Uncontrolled Intersections}.
\newblock \bibinfo{journal}{\emph{IEEE Trans. Intell. Transp. Syst.}}
  \bibinfo{volume}{23}, \bibinfo{number}{2} (\bibinfo{year}{2022}),
  \bibinfo{pages}{1428--1442}.
\newblock
\href{https://doi.org/10.1109/TITS.2020.3026160}{doi:\nolinkurl{10.1109/TITS.2020.3026160}}


\bibitem[Lin et~al\mbox{.}(2025)]%
        {11130528}
\bibfield{author}{\bibinfo{person}{Zhihao Lin}, \bibinfo{person}{Jianglin Lan},
  \bibinfo{person}{Christos Anagnostopoulos}, \bibinfo{person}{Zhen Tian},
  {and} \bibinfo{person}{David Flynn}.} \bibinfo{year}{2025}\natexlab{}.
\newblock \showarticletitle{Safety-Critical Multi-Agent MCTS for Mixed Traffic
  Coordination at Unsignalized Intersections}.
\newblock \bibinfo{journal}{\emph{IEEE Transactions on Intelligent
  Transportation Systems}} \bibinfo{volume}{26}, \bibinfo{number}{11}
  (\bibinfo{year}{2025}), \bibinfo{pages}{18992--19006}.
\newblock
\href{https://doi.org/10.1109/TITS.2025.3598727}{doi:\nolinkurl{10.1109/TITS.2025.3598727}}


\bibitem[Lin et~al\mbox{.}(2026a)]%
        {lin2026prioritycoordinationgameshodge}
\bibfield{author}{\bibinfo{person}{Zhihao Lin}, \bibinfo{person}{Jianglin Lan},
  \bibinfo{person}{Anh-Tu Nguyen}, {and} \bibinfo{person}{Yoshinobu Kawahara}.}
  \bibinfo{year}{2026}\natexlab{a}.
\newblock \bibinfo{title}{Priority Coordination Games: Hodge Decomposition and
  a Sharp Design Limit}.
\newblock
\showeprint[arxiv]{2610.05832}~[cs.GT]
\urldef\tempurl%
\url{https://arxiv.org/abs/2610.05832}
\showURL{%
\tempurl}


\bibitem[Lin et~al\mbox{.}(2026b)]%
        {TAVV6081}
\bibfield{author}{\bibinfo{person}{Zhihao Lin}, \bibinfo{person}{Lin Wu},
  \bibinfo{person}{Zhen Tian}, \bibinfo{person}{Alessio Lomuscio}, {and}
  \bibinfo{person}{Jianglin Lan}.} \bibinfo{year}{2026}\natexlab{b}.
\newblock \showarticletitle{Scalable and Safe Multi-Agent Coordination with
  Reconstructed Level-k Monte Carlo Tree Search}. In
  \bibinfo{booktitle}{\emph{Proceedings of the 25th International Conference on
  Autonomous Agents and Multiagent Systems}} (Paphos, Cyprus)
  \emph{(\bibinfo{series}{AAMAS '26})}. \bibinfo{publisher}{International
  Foundation for Autonomous Agents and Multiagent Systems},
  \bibinfo{address}{Richland, SC}, \bibinfo{pages}{394--402}.
\newblock
\showISBNx{9798400723179}
\href{https://doi.org/10.65109/TAVV6081}{doi:\nolinkurl{10.65109/TAVV6081}}


\bibitem[Marden et~al\mbox{.}(2009)]%
        {marden2009}
\bibfield{author}{\bibinfo{person}{Jason~R Marden}, \bibinfo{person}{G{\"u}rdal
  Arslan}, {and} \bibinfo{person}{Jeff~S Shamma}.}
  \bibinfo{year}{2009}\natexlab{}.
\newblock \showarticletitle{Cooperative control and potential games}.
\newblock \bibinfo{journal}{\emph{IEEE Transactions on Systems, Man, and
  Cybernetics, Part B (Cybernetics)}} \bibinfo{volume}{39}, \bibinfo{number}{6}
  (\bibinfo{year}{2009}), \bibinfo{pages}{1393--1407}.
\newblock


\bibitem[Marden and Shamma(2012)]%
        {marden2012}
\bibfield{author}{\bibinfo{person}{Jason~R Marden} {and}
  \bibinfo{person}{Jeff~S Shamma}.} \bibinfo{year}{2012}\natexlab{}.
\newblock \showarticletitle{Revisiting log-linear learning: Asynchrony,
  completeness and payoff-based implementation}.
\newblock \bibinfo{journal}{\emph{Games and Economic Behavior}}
  \bibinfo{volume}{75}, \bibinfo{number}{2} (\bibinfo{year}{2012}),
  \bibinfo{pages}{788--808}.
\newblock


\bibitem[Mehr et~al\mbox{.}(2023)]%
        {10021943}
\bibfield{author}{\bibinfo{person}{Negar Mehr}, \bibinfo{person}{Mingyu Wang},
  \bibinfo{person}{Maulik Bhatt}, {and} \bibinfo{person}{Mac Schwager}.}
  \bibinfo{year}{2023}\natexlab{}.
\newblock \showarticletitle{Maximum-Entropy Multi-Agent Dynamic Games: Forward
  and Inverse Solutions}.
\newblock \bibinfo{journal}{\emph{IEEE Trans. Robot.}} \bibinfo{volume}{39},
  \bibinfo{number}{3} (\bibinfo{year}{2023}), \bibinfo{pages}{1801--1815}.
\newblock
\href{https://doi.org/10.1109/TRO.2022.3232300}{doi:\nolinkurl{10.1109/TRO.2022.3232300}}


\bibitem[Monderer and Shapley(1996)]%
        {monderer1996}
\bibfield{author}{\bibinfo{person}{Dov Monderer} {and} \bibinfo{person}{Lloyd~S
  Shapley}.} \bibinfo{year}{1996}\natexlab{}.
\newblock \showarticletitle{Potential games}.
\newblock \bibinfo{journal}{\emph{Games and economic behavior}}
  \bibinfo{volume}{14}, \bibinfo{number}{1} (\bibinfo{year}{1996}),
  \bibinfo{pages}{124--143}.
\newblock


\bibitem[Peng et~al\mbox{.}(2021)]%
        {peng2021connected}
\bibfield{author}{\bibinfo{person}{B. Peng}, \bibinfo{person}{M.~F. Keskin},
  \bibinfo{person}{B. Kulcs{\'a}r}, {and} \bibinfo{person}{H. Wymeersch}.}
  \bibinfo{year}{2021}\natexlab{}.
\newblock \showarticletitle{Connected Autonomous Vehicles for Improving Mixed
  Traffic Efficiency in Unsignalized Intersections with Deep Reinforcement
  Learning}.
\newblock \bibinfo{journal}{\emph{Commun. Transp. Res.}}  \bibinfo{volume}{1}
  (\bibinfo{year}{2021}), \bibinfo{pages}{100017}.
\newblock
\href{https://doi.org/10.1016/j.commtr.2021.100017}{doi:\nolinkurl{10.1016/j.commtr.2021.100017}}


\bibitem[Peters et~al\mbox{.}(2020)]%
        {peters2020}
\bibfield{author}{\bibinfo{person}{Lasse Peters}, \bibinfo{person}{David
  Fridovich-Keil}, \bibinfo{person}{Claire~J. Tomlin}, {and}
  \bibinfo{person}{Zachary~N. Sunberg}.} \bibinfo{year}{2020}\natexlab{}.
\newblock \showarticletitle{Inference-Based Strategy Alignment for General-Sum
  Differential Games}. In \bibinfo{booktitle}{\emph{Proceedings of the 19th
  International Conference on Autonomous Agents and MultiAgent Systems}}
  (Auckland, New Zealand) \emph{(\bibinfo{series}{AAMAS '20})}.
  \bibinfo{publisher}{International Foundation for Autonomous Agents and
  Multiagent Systems}, \bibinfo{address}{Richland, SC},
  \bibinfo{pages}{1037–1045}.
\newblock
\showISBNx{9781450375184}


\bibitem[Rosenthal(1973)]%
        {rosenthal1973}
\bibfield{author}{\bibinfo{person}{Robert~W. Rosenthal}.}
  \bibinfo{year}{1973}\natexlab{}.
\newblock \showarticletitle{A Class of Games Possessing Pure-Strategy {Nash}
  Equilibria}.
\newblock \bibinfo{journal}{\emph{International Journal of Game Theory}}
  \bibinfo{volume}{2}, \bibinfo{number}{1} (\bibinfo{year}{1973}),
  \bibinfo{pages}{65--67}.
\newblock


\bibitem[Sandholm(2010)]%
        {sandholm2010}
\bibfield{author}{\bibinfo{person}{William~H Sandholm}.}
  \bibinfo{year}{2010}\natexlab{}.
\newblock \showarticletitle{Decompositions and potentials for normal form
  games}.
\newblock \bibinfo{journal}{\emph{Games and Economic Behavior}}
  \bibinfo{volume}{70}, \bibinfo{number}{2} (\bibinfo{year}{2010}),
  \bibinfo{pages}{446--456}.
\newblock


\bibitem[Shi et~al\mbox{.}(2025)]%
        {11034721}
\bibfield{author}{\bibinfo{person}{Qinru Shi}, \bibinfo{person}{Meiqin Liu},
  \bibinfo{person}{Senlin Zhang}, {and} \bibinfo{person}{Xuguang Lan}.}
  \bibinfo{year}{2025}\natexlab{}.
\newblock \showarticletitle{Reinforcement Learning for Multi-Agent Path Finding
  in Large-Scale Warehouses via Distributed Policy Evolution}.
\newblock \bibinfo{journal}{\emph{IEEE Robot. Autom. Lett.}}
  \bibinfo{volume}{10}, \bibinfo{number}{8} (\bibinfo{year}{2025}),
  \bibinfo{pages}{7843--7850}.
\newblock
\href{https://doi.org/10.1109/LRA.2025.3579647}{doi:\nolinkurl{10.1109/LRA.2025.3579647}}


\bibitem[Stahl~II and Wilson(1994)]%
        {stahl1994}
\bibfield{author}{\bibinfo{person}{Dale~O Stahl~II} {and}
  \bibinfo{person}{Paul~W Wilson}.} \bibinfo{year}{1994}\natexlab{}.
\newblock \showarticletitle{Experimental evidence on players' models of other
  players}.
\newblock \bibinfo{journal}{\emph{Journal of economic behavior \&
  organization}} \bibinfo{volume}{25}, \bibinfo{number}{3}
  (\bibinfo{year}{1994}), \bibinfo{pages}{309--327}.
\newblock


\bibitem[Xu et~al\mbox{.}(2018)]%
        {xu2018}
\bibfield{author}{\bibinfo{person}{Biao Xu}, \bibinfo{person}{Shengbo~Eben Li},
  \bibinfo{person}{Yougang Bian}, \bibinfo{person}{Shen Li},
  \bibinfo{person}{Xuegang~Jeff Ban}, \bibinfo{person}{Jianqiang Wang}, {and}
  \bibinfo{person}{Keqiang Li}.} \bibinfo{year}{2018}\natexlab{}.
\newblock \showarticletitle{Distributed Conflict-Free Cooperation for Multiple
  Connected Vehicles at Unsignalized Intersections}.
\newblock \bibinfo{journal}{\emph{Transportation Research Part C: Emerging
  Technologies}}  \bibinfo{volume}{93} (\bibinfo{year}{2018}),
  \bibinfo{pages}{322--334}.
\newblock


\bibitem[Young(1993)]%
        {young1993evolution}
\bibfield{author}{\bibinfo{person}{H.~Peyton Young}.}
  \bibinfo{year}{1993}\natexlab{}.
\newblock \showarticletitle{The Evolution of Conventions}.
\newblock \bibinfo{journal}{\emph{Econometrica}} \bibinfo{volume}{61},
  \bibinfo{number}{1} (\bibinfo{year}{1993}), \bibinfo{pages}{57--84}.
\newblock


\bibitem[Yuan et~al\mbox{.}(2024)]%
        {10173724}
\bibfield{author}{\bibinfo{person}{M. Yuan}, \bibinfo{person}{J. Shan}, {and}
  \bibinfo{person}{H. Schofield}.} \bibinfo{year}{2024}\natexlab{}.
\newblock \showarticletitle{Scalable Game-Theoretic Decision-Making for
  Self-Driving Cars at Unsignalized Intersections}.
\newblock \bibinfo{journal}{\emph{IEEE Trans. Ind. Electron.}}
  \bibinfo{volume}{71}, \bibinfo{number}{6} (\bibinfo{year}{2024}),
  \bibinfo{pages}{5920--5930}.
\newblock
\href{https://doi.org/10.1109/TIE.2023.3290255}{doi:\nolinkurl{10.1109/TIE.2023.3290255}}


\bibitem[Zanardi et~al\mbox{.}(2021)]%
        {zanardi2021}
\bibfield{author}{\bibinfo{person}{Alessandro Zanardi}, \bibinfo{person}{Enrico
  Mion}, \bibinfo{person}{Mattia Bruschetta}, \bibinfo{person}{Saverio
  Bolognani}, \bibinfo{person}{Andrea Censi}, {and} \bibinfo{person}{Emilio
  Frazzoli}.} \bibinfo{year}{2021}\natexlab{}.
\newblock \showarticletitle{Urban Driving Games With Lexicographic Preferences
  and Socially Efficient Nash Equilibria}.
\newblock \bibinfo{journal}{\emph{IEEE Robotics and Automation Letters}}
  \bibinfo{volume}{6}, \bibinfo{number}{3} (\bibinfo{year}{2021}),
  \bibinfo{pages}{4978--4985}.
\newblock
\href{https://doi.org/10.1109/LRA.2021.3068657}{doi:\nolinkurl{10.1109/LRA.2021.3068657}}


\end{thebibliography}

\ifwithSM
\clearpage
\onecolumn
\appendix
\setcounter{section}{0}
\setcounter{equation}{0}
\setcounter{table}{0}
\setcounter{figure}{0}
\renewcommand{\thesection}{S\arabic{section}}
\renewcommand{\theequation}{S\arabic{equation}}
\renewcommand{\thetable}{S\arabic{table}}
\renewcommand{\thefigure}{S\arabic{figure}}
\newtheorem{claim}{Claim}[section]

\begin{center}
{\Large\bfseries Supplementary Material}\\[4pt]
{\large Who Pays for a Tie? The Tie-Pattern Law of Harmonic Energy in
Priority Coordination}
\end{center}
\noindent This supplement gives (i) the computations behind steps~(2)
and~(3) of the proof of Theorem~\ref{thm:pattern} (the tie-pattern law), which the main
text states in compressed form; (ii) the counterexample cited in the
scope discussion of Proposition~\ref{prop:priced}; (iii) the least-squares Hodge
projections behind Corollary~\ref{cor:randtie}; (iv) the tie weights of every
kind of pair on the intersection; (v) snapshots and velocity
profiles of the intersection under all four level-$k$ rules; (vi) the
learning experiments behind the paragraph ``Who pays under learning''
of Section~\ref{sec:ties}; (vii) the best-response dynamics behind
Proposition~\ref{prop:settle}; (viii) the setting of the
simultaneous-arrival runs of Table~\ref{tab:tie}; and (ix) a description of the code
that checks every closed form of the paper in exact arithmetic.
Equation, theorem and figure numbers without the prefix~S refer to the
main text.

\section{Setting and Notation}\label{sm:setting}

Fix an agent $i$ of degree $d=d_i$ and a tie pattern~$\tau$.  Given
$\tau$, the levels of the tie classes form a uniformly random injective
assignment of $\{0,\dots,K-1\}$ to the classes, so the level $x=s_i$ is
uniform on $\{0,\dots,K-1\}$, and, given $x$, a neighbour that is not
tied with $i$ sits at a level uniform on the other $K-1$ values;  two
untied neighbours that are not tied with each other sit at a uniformly
random ordered pair of distinct levels different from~$x$.  Let $\prec$
be a uniformly random total order of the agents, independent of the
levels, used as the protocol.

For a target level $y>x$ put $\ell=y-x$, $q=K-\ell$, $\bar\ell=\ell/K$
and, for every neighbour $j$,
\[
I_j=\mathbf 1[x<s_j<y]+\mathbf 1[s_j=x,\;j\prec i]+\mathbf 1[s_j=y,\;i\prec j],
\qquad X_j=I_j-\bar\ell .
\]
By Proposition~\ref{prop:hflow} the harmonic flow of the move $s_i=x\to y$ is
$\sum_{j\in \calN(i)}X_j$, so
\begin{equation}\label{sm:Hi}
\bar H_i=\sum_{y>x}\E_\prec\Big[\Big(\sum_jX_j\Big)^2\Big]
=\sum_{y>x}\Big[\sum_j\E_\prec X_j^2+\sum_{j\neq k}\E_\prec X_jX_k\Big].
\end{equation}
We use the functions of a level $v$
\[
\epsilon(v)=\begin{cases}1,&x<v<y,\\ \tfrac12,&v\in\{y,x\},\\ 0,&\text{otherwise},\end{cases}
\qquad \Phi(v)=\epsilon(v)-\bar\ell,
\]
and the two numbers
\[
\eta=\tfrac12-\bar\ell=\Phi(y)=\Phi(x),\qquad
\Xi=\sum_{v=0}^{K-1}\Phi(v)^2=(\ell-1)(1-\bar\ell)^2+2\eta^2+(q-1)\bar\ell^2 .
\]
Since $\sum_v\epsilon(v)=(\ell-1)+1=\ell=K\bar\ell$, we have
$\sum_v\Phi(v)=0$ and therefore
\begin{equation}\label{sm:sumPhi}
\sum_{v\neq x}\Phi(v)=-\eta,\qquad \sum_{v\neq x}\Phi(v)^2=\Xi-\eta^2 .
\end{equation}

\section{The Order Covariances}\label{sm:cov}

Only three agents' relative order ever matters.  For a uniformly random
order of $\{i,j,k\}$:
\begin{align*}
\Pr[j\prec i]&=\tfrac12, &
\Pr[j\prec i,\;k\prec i]&=\tfrac13, &
\Pr[i\prec j,\;i\prec k]&=\tfrac13, &
\Pr[j\prec i\prec k]&=\tfrac16 .
\end{align*}
Hence two order indicators that compare $j$ and $k$ with $i$
\emph{from the same side} (both before $i$, or both after $i$) have
covariance $\frac13-\frac14=+\frac1{12}$, and two that compare them
\emph{from opposite sides} have covariance $\frac16-\frac14=-\frac1{12}$.
A neighbour's indicator is random only if $s_j\in\{y,x\}$; in that case
$\E_\prec I_j=\frac12=\epsilon(s_j)$, and in all cases
\begin{equation}\label{sm:EI}
\E_\prec X_j=\Phi(s_j).
\end{equation}

\section{Step (3): The Conditional Constants}\label{sm:constants}

For each type of neighbour (one-body) or pair of neighbours (two-body)
we compute the expectation, over $\prec$ and over the levels given
$\tau$ and $x$, of the corresponding term of~\eqref{sm:Hi}, summed over
$y>x$; averaging over $x$ then multiplies by $\frac1K$ and turns
$\sum_x\sum_{y>x}$ into $\sum_{x<y}$, the sum over the $\binom K2$ pairs
of levels.

\subsection*{One-body terms}

\emph{$j$ tied with $i$} ($s_j=x$).  $I_j=\mathbf 1[j\prec i]$, so
$\E X_j^2=\frac12(1-\bar\ell)^2+\frac12\bar\ell^2=\frac14+\eta^2$, and
\[
\varpi_1^{\rm t}=\frac1K\sum_{x<y}\Big(\frac14+\eta^2\Big).
\]

\emph{$j$ not tied with $i$} ($s_j=v\neq x$, uniform on $K-1$ values).
For $x<v<y$, $X_j^2=(1-\bar\ell)^2$; for $v=y$, $\E X_j^2=\frac14+\eta^2$;
otherwise $X_j^2=\bar\ell^2$.  Summing over the $K-1$ values,
$(\ell-1)(1-\bar\ell)^2+\frac14+\eta^2+(q-1)\bar\ell^2=\Xi-\eta^2+\frac14$,
so
\[
\varpi_1^{\rm f}=\frac1K\sum_{x<y}\frac{\Xi-\eta^2+\frac14}{K-1}.
\]

\subsection*{Two-body terms}

By~\eqref{sm:EI}, $\E_\prec X_jX_k=\Phi(s_j)\Phi(s_k)+\Cov_\prec(I_j,I_k)$,
and the covariance is nonzero only when both indicators are random.

\emph{All three tied} ($s_j=s_k=x$).  Both $j$ and $k$ are compared with
$i$ from the same side: $\eta^2+\frac1{12}$.

\emph{Exactly one tied with $i$} ($s_j=x$, $s_k=v\neq x$).  The covariance
is nonzero only for $v=y$, where $j$ must precede and $k$ follow $i$:
$-\frac1{12}$.  Averaging over $v$ with~\eqref{sm:sumPhi},
\[
\frac{\Phi(x)\sum_{v\neq x}\Phi(v)-\frac1{12}}{K-1}
=-\frac{\eta^2+\frac1{12}}{K-1}.
\]

\emph{$j\sim k$, not tied with $i$} ($s_j=s_k=v\neq x$).  For $v=y$ both
must follow $i$: covariance $+\frac1{12}$.  Averaging,
\[
\frac{\sum_{v\neq x}\Phi(v)^2+\frac1{12}}{K-1}=\frac{\Xi-\eta^2+\frac1{12}}{K-1}.
\]

\emph{All distinct} ($s_j=v$, $s_k=w$, $v\neq w$, both $\neq x$).  At most
one of $v,w$ equals $y$, so at most one indicator is random and the
covariance vanishes.  Averaging over the $(K-1)(K-2)$ ordered pairs,
\[
\frac{\big(\sum_{v\neq x}\Phi(v)\big)^2-\sum_{v\neq x}\Phi(v)^2}{(K-1)(K-2)}
=\frac{2\eta^2-\Xi}{(K-1)(K-2)} .
\]
For $K=2$ this type cannot occur (three agents with pairwise distinct
levels need $K\ge3$) and it does not enter.

Each constant $\varpi$ is $\frac1K\sum_{x<y}$ of its line.

\subsection*{The two sums}

$\eta$ and $\Xi$ depend on the pair $(x,y)$ only through $\ell$, and
$\ell$ occurs $K-\ell$ times among the pairs.

\begin{claim}\label{sm:E2}
$\Xi-K\eta^2=\dfrac{2\ell q}{K}-\dfrac{K+2}{4}$.
\end{claim}
\begin{proof}
Multiply $\Xi$ by $K^2$: $K^2\Xi=(\ell-1)q^2+(q-1)\ell^2+\frac12(K-2\ell)^2$,
using $1-\bar\ell=q/K$ and $\eta=(K-2\ell)/(2K)$.  With $\ell+q=K$,
$(\ell-1)q^2+(q-1)\ell^2=\ell q(\ell+q)-(\ell^2+q^2)=K\ell q-(K^2-2\ell q)
=(K+2)\ell q-K^2$, and $(K-2\ell)^2=(q-\ell)^2=(\ell+q)^2-4\ell q
=K^2-4\ell q$.  Hence $K^2\Xi=(K+2)\ell q-K^2+\frac12K^2-2\ell q=K\ell q-\frac12K^2$,
i.e.\ $\Xi=\frac{\ell q}K-\frac12$, while
$K\eta^2=\frac{(K-2\ell)^2}{4K}=\frac K4-\frac{\ell q}K$.  Subtracting
gives the claim.
\end{proof}

\begin{claim}\label{sm:sums}
$\displaystyle\sum_{x<y}\eta^2=\frac{(K-1)(K-2)}{24}$ and
$\displaystyle\sum_{x<y}\big(\Xi-K\eta^2\big)=\frac{K(K-1)(K-2)}{24}$.
\end{claim}
\begin{proof}
With $\sum_{\ell=1}^{K-1}(K-\ell)=\binom K2$ and
$\sum_{\ell=1}^{K-1}(K-\ell)\,\ell(K-\ell)=\sum_{\ell=1}^{K-1}\ell q^2
=\frac{K^2(K^2-1)}{12}$ (by the symmetry $\ell\leftrightarrow q$ this equals
$\frac K2\sum_\ell \ell q=\frac K2\cdot\frac{K(K^2-1)}6$),
the sum $\sum_{x<y}\ell q/K=\frac{K(K^2-1)}{12}$.  Then
$\sum_{x<y}K\eta^2=\frac K4\binom K2-\frac{K(K^2-1)}{12}=\frac{K(K-1)(K-2)}{24}$,
which is the first identity times $K$, and by Claim~\ref{sm:E2}
$\sum_{x<y}(\Xi-K\eta^2)=\frac{K(K^2-1)}6-\frac{K+2}4\binom K2=\frac{K(K-1)(K-2)}{24}$.
\end{proof}

\subsection*{The constants}

Write $P=\binom K2$, $D=\sum_{x<y}\eta^2$ and
$\Sigma=\sum_{x<y}(\Xi-K\eta^2)$, so that
$\sum_{x<y}(\Xi-\eta^2)=\Sigma+(K-1)D$ and
$\sum_{x<y}(2\eta^2-\Xi)=-\Sigma-(K-2)D$.  By Claim~\ref{sm:sums},
\begin{align*}
\varpi_{\rm all}&=\frac{D+P/12}{K}=\frac{(K-1)^2}{12K}, &
\varpi_{\rm one}&=-\frac{D+P/12}{K(K-1)}=-\frac{K-1}{12K},\\
\varpi_{\rm pair}&=\frac{\Sigma+(K-1)D+P/12}{K(K-1)}=\frac{(K-1)^2}{12K}, &
\varpi_{\rm dist}&=-\frac{\Sigma+(K-2)D}{K(K-1)(K-2)}=-\frac{K-1}{12K},\\
\varpi_1^{\rm t}&=\frac{P/4+D}{K}=\frac{(K-1)(2K-1)}{12K}, &
\varpi_1^{\rm f}&=\frac{\Sigma+(K-1)D+P/4}{K(K-1)}=\frac{K^2-K+1}{12K}.
\end{align*}
(For $K=2$, $D=\Sigma=0$ and $\varpi_{\rm dist}$ is not needed.)

\paragraph{One identity, two coincidences.}  Subtracting the lines
termwise,
\[
\varpi_{\rm one}-\varpi_{\rm dist}=\frac{\Theta}{K(K-1)(K-2)},\qquad
\varpi_{\rm pair}-\varpi_{\rm all}=\frac{\Theta}{K(K-1)},\qquad
\Theta:=\Sigma-\frac{K-2}{12}\,P ,
\]
and $\Theta=\frac{K(K-1)(K-2)}{24}-\frac{K-2}{12}\cdot\frac{K(K-1)}2=0$.
Both coincidences $\varpi_{\rm one}=\varpi_{\rm dist}$ and
$\varpi_{\rm pair}=\varpi_{\rm all}$, on which the exactness of the law
rests, are the single identity $\Theta=0$.

\section{Step (2): Counting by Type}\label{sm:counting}

Let $n_t$ be the number of neighbours of $i$ tied with $i$ and $n_c$ the
number of unordered pairs of neighbours tied with each other but not
with~$i$.  The $d(d-1)$ ordered pairs of distinct neighbours split as
\[
\underbrace{n_t(n_t-1)}_{\rm all\ tied}\;+\;
\underbrace{2n_t(d-n_t)}_{\rm one\ tied}\;+\;
\underbrace{2n_c}_{j\sim k\not\sim i}\;+\;
\underbrace{(d-n_t)(d-n_t-1)-2n_c}_{\rm all\ distinct},
\]
and the $d$ neighbours split into $n_t$ tied and $d-n_t$ untied ones.
Hence
\begin{align*}
\E[\bar H_i\mid\tau]&=n_t\varpi_1^{\rm t}+(d-n_t)\varpi_1^{\rm f}
+n_t(n_t-1)\varpi_{\rm all}+2n_t(d-n_t)\varpi_{\rm one}\\
&\quad+2n_c\varpi_{\rm pair}+\big[(d-n_t)(d-n_t-1)-2n_c\big]\varpi_{\rm dist}.
\end{align*}
Collecting powers of $n_t$ and writing $n_t^2=2\binom{n_t}2+n_t$ gives
the expression in step~(2) of the main text:
\begin{align*}
\E[\bar H_i\mid\tau]
&=2(\varpi_{\rm pair}-\varpi_{\rm dist})\,n_c
 +2(\varpi_{\rm all}-2\varpi_{\rm one}+\varpi_{\rm dist})\tbinom{n_t}2\\
&\quad+\big[\varpi_1^{\rm t}-\varpi_1^{\rm f}+2(d-1)(\varpi_{\rm one}-\varpi_{\rm dist})\big]\,n_t
+d\varpi_1^{\rm f}+d(d-1)\varpi_{\rm dist}.
\end{align*}
With the constants of Section~\ref{sm:constants}: the coefficient of
$n_t$ is $\varpi_1^{\rm t}-\varpi_1^{\rm f}=\frac{K-2}{12}$; the
coefficient of $\binom{n_t}2$ is
$2(\varpi_{\rm all}-2\varpi_{\rm one}+\varpi_{\rm dist})=2(\varpi_{\rm all}-\varpi_{\rm dist})$,
which equals the coefficient of $n_c$,
$2(\varpi_{\rm pair}-\varpi_{\rm dist})=\frac{K-1}6$.  Since ties are
transitive, a pair of neighbours exactly one of which is tied with~$i$
is never tied; the tied pairs of neighbours are therefore the
$\binom{n_t}2$ pairs tied with~$i$ and the $n_c$ others, so $\sum_{\{j,k\}\subseteq \calN(i)}\tau_{jk}=\binom{n_t}2+n_c$ and the two
terms merge into $\frac{K-1}6\sum_{\{j,k\}\subseteq \calN(i)}\tau_{jk}$.  The
constant is
\[
d\,\frac{K^2-K+1}{12K}-d(d-1)\frac{K-1}{12K}=\chi_i .
\]
This is~\eqref{eq:perplayer}.

\paragraph{Remark (sign of the intercept).}  $\chi_i$ is negative
once $(d_i-1)(K-1)>K^2-K+1$.  This is no contradiction: an agent with
$d_i\ge K$ cannot have a closed neighbourhood free of ties (pigeonhole),
so the intercept is an extrapolation, not the energy of an attainable
pattern.  For the same reason we do not express the tie terms as a
\emph{share} of the expected energy in general; Corollary~\ref{cor:charge} states both
expectations separately.

\section{Tie Weights on the Intersection}\label{sm:weights}

Table~\ref{tab:weights} lists the weight of every kind of tied pair in
Equation~\eqref{eq:pattern} on the intersection of
Example~\ref{ex:intersection} at $K=3$, with the number of pairs of
each kind; Figure~\ref{fig:intersection}b of the main text highlights
one pair of each kind.

\begin{table}[ht]\centering
\caption{Weight of a tied pair in~\eqref{eq:pattern} on the
intersection, $K=3$: $\frac16$ if the pair conflicts plus $\frac13$
per common neighbour.}\label{tab:weights}
\small
\begin{tabular*}{\columnwidth}{@{\extracolsep{\fill}}lcccc}\toprule
pair & \# & conflict & common & weight\\\midrule
turner--turner, adjacent & 4 & yes & 1 & $1/2$\\
straight--straight, adjacent & 4 & yes & 1 & $1/2$\\
turner--straight, crossing & 8 & yes & 2 & $5/6$\\
any pair that never meets & 12 & no & 2 & $2/3$\\
\bottomrule\end{tabular*}
\end{table}

\section{A Counterexample for Proposition~\ref{prop:priced}(b)}\label{sm:cyclic}

Proposition~\ref{prop:priced}(b) uses the index protocol.  Let $C$ be the triangle on
$\{0,1,2\}$, $K=2$, and break ties cyclically: $0$ beats $1$, $1$ beats
$2$, $2$ beats $0$.  At the profile $(1,1,1)$ every agent loses exactly
one tie, so $\pos_C=1$ and $u_i=-1-c$.  Lowering to level $0$ puts $i$
behind both neighbours: $u_i=-2$.  Hence $(1,1,1)$ is a pure Nash
equilibrium for every $c<1$.

\section{Proof of Corollary~\ref{cor:law}}\label{sm:corlaw}

\begin{proof}
Every pair has weight $\frac{K-2}6+(N-2)\frac{K-1}6=\alpha$, and
$\beta=\chi_{K_N}$, so~\eqref{eq:pattern} gives
$\E[\bar H\mid A]=\alpha A+\beta$.  For a permutation $\sigma$ of the
agents, $H(\sigma s)$ is the energy under the order~$\sigma$; the law
of $s$ given $A$ is exchangeable, so $\E[H\mid A]=\E[\bar H\mid A]$.
\end{proof}

\section{Proof of Lemma~\ref{lem:pairwise}}\label{sm:pairwiseproof}

\begin{proof}
The game graph is a product of complete graphs, so its Laplacian is
$K\sum_i(I-A_i)$ with $A_i$ the average over~$s_i$, and the normal
equation reads $\sum_i(I-A_i)\phi^\star=g:=\sum_i(u_i-A_iu_i)$: the
Hodge potential divides each Hoeffding component of~$g$ by its order.
Here $u_i-A_iu_i=\mathsf a_i(s_i)+\sum_{j\in \calN(i)}\omega_{ij}(s_i,s_j)$,
so the one-agent components of~$g$ are $\mathsf a_i$ and the two-agent
components are $\omega_{ij}+\omega_{ji}=2\omega^+_{ij}$, which gives
$\phi^\star$.  Subtracting its flow leaves the flow of
$\sum_j\omega^-_{ij}$, and the energies follow from orthogonality
and $\|\omega_{ij}\|^2+\|\omega_{ji}\|^2=2\|\omega^+_{ij}\|^2+2\|\omega^-_{ij}\|^2$.
\end{proof}

\section{Proof of Proposition~\ref{prop:priced}}\label{sm:pricedproof}

\begin{proof}
(a) The price replaces the own effect $d_i(x-\bar s)/K$ by
$(d_i/K-c_i)(x-\bar s)$ and nothing else; apply
Lemma~\ref{lem:pairwise}.  If all others mix uniformly,
$\E[u_i\mid s_i=x]$ is constant plus $x(d_i/K-c)$.
(b) Let $s$ be a pure equilibrium.  An agent with $s_i\ge1$ loses
$L_i\ge c>0$, hence $L_i\ge1$, positions by lowering one level; an
agent with $s_i\le K-2$ overtakes $W_i\le c<1$, hence $W_i=0$,
neighbours by raising one level.  If all agents are at level $0$,
take an edge $\{i,j\}$, $i<j$: raising $j$ overtakes $i$, so
$W_j\ge1$.  Otherwise let $i^\ast$ be the largest-index agent at the
highest occupied level $s_{\max}\ge1$.  Since $L_{i^\ast}\ge1$, some
neighbour $j$ lies at $s_{\max}-1$ with $j<i^\ast$; raising one level,
$j$ ties $i^\ast$ and is served first, so $W_j\ge1$.  Both cases contradict.
(c) At $s=0$, $u_i=-\lambda_i$; raising to level $t\ge1$ serves $i$ first
at payoff $-ct$, best at $t=1$, which is profitable iff $c<\lambda_i$.
\end{proof}

\section{Random Tie-Breaking: Least-Squares Hodge Projection}\label{sm:randtie}

Table~\ref{tab:randtie} reports the harmonic energy of the linear game
under the index protocol and under uniformly random tie-breaking
(payoffs taken in expectation), obtained by a least-squares Hodge
projection of the flow on the full game graph, independently of
Proposition~\ref{prop:energies} and Corollary~\ref{cor:randtie}.  The potential
energy is the same in both cases, and the ratio of the harmonic
energies is $(K-2)/(K+1)$ on every graph, as
Corollary~\ref{cor:randtie} asserts and Figure~\ref{fig:variance}
displays.

\begin{table}[ht]\centering
\caption{Harmonic energy under the index protocol and under random
tie-breaking, by least-squares Hodge projection; the potential energy is the
same in both cases.  The last row is the ratio, $(K{-}2)/(K{+}1)$ on
every graph (Corollary~\ref{cor:randtie}).}\label{tab:randtie}
\small
\begin{tabular}{lcccccc}\toprule
& \multicolumn{3}{c}{$E_\harm$, index} & \multicolumn{3}{c}{$E_\harm$, random}\\
\cmidrule(lr){2-4}\cmidrule(lr){5-7}
Graph & $K{=}2$ & $3$ & $4$ & $2$ & $3$ & $4$\\\midrule
$P_4$ & 12 & 108 & 480 & 0 & 27 & 192\\
$S_4$ & 12 & 108 & 480 & 0 & 27 & 192\\
$C_4$ & 16 & 144 & 640 & 0 & 36 & 256\\
$K_4$ & 24 & 216 & 960 & 0 & 54 & 384\\\midrule
ratio & \multicolumn{3}{c}{--} & $0$ & $\frac14$ & $\frac25$\\
\bottomrule\end{tabular}
\end{table}

\section{The Intersection under Four \texorpdfstring{Level-$k$}{Level-k} Rules}\label{sm:fourrules}

\paragraph{Planner.}  Each vehicle follows a kinematic unicycle model
along its reference path, starts $18$\,m from the centre at
$9$\,km/h, and solves a receding-horizon optimal-control problem
subject to a speed limit of $20$\,km/h, acceleration in
$[-4,4.5]$\,m/s$^2$, and a collision penalty on circle approximations
of the vehicle bodies; a vehicle at level~$k$ plans against the plans
of level~$k{-}1$.

Table~\ref{tab:swap} of the main text summarises four level-$k$
assignments: all vehicles at level~$1$, all at level~$2$, and
Configs~A and~B.  Figure~\ref{sm:fig:snap} shows snapshots of all four
runs; its first two rows are Configs~A and~B.
Figure~\ref{sm:fig:velo} shows the velocity profiles, and
Table~\ref{sm:tab:stats} collects per-vehicle statistics.  Under all four
rules the vehicles reach every conflict point in the same order
(Section~\ref{sec:illustration}); the rules differ only in how much each
vehicle slows down.  With a common level (rows~3--4 of
Figure~\ref{sm:fig:snap}, panels (a)--(b) of Figure~\ref{sm:fig:velo})
the two axis groups behave identically and their curves coincide;
Configs~A and~B exchange the roles of the two groups.

\begin{figure}[ht]\centering
\setlength{\tabcolsep}{1pt}
\begin{tabular}{@{}r@{\hspace{3pt}}cccc@{}}
\raisebox{0.11\textwidth}{\rotatebox{90}{\small Config A}} &
\includegraphics[width=0.235\textwidth]{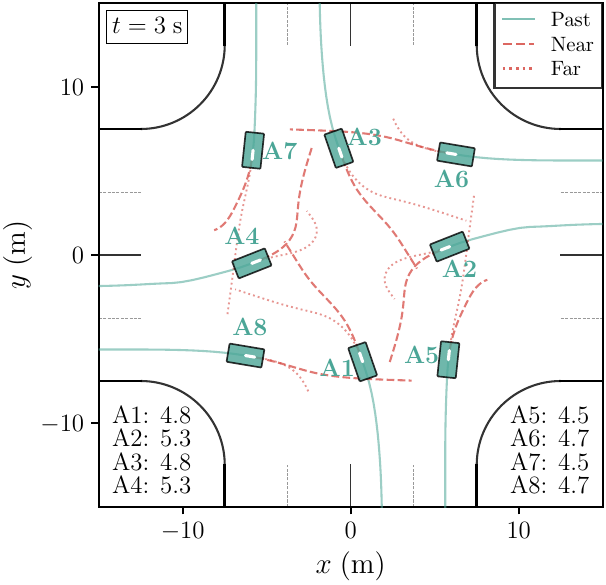} &
\includegraphics[width=0.235\textwidth]{figs/A/configA_4.0s.pdf} &
\includegraphics[width=0.235\textwidth]{figs/A/configA_5.0s.pdf} &
\includegraphics[width=0.235\textwidth]{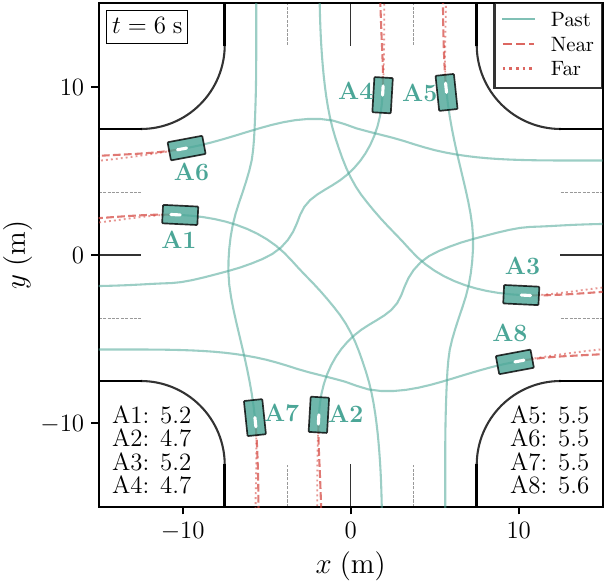}\\
\raisebox{0.11\textwidth}{\rotatebox{90}{\small Config B}} &
\includegraphics[width=0.235\textwidth]{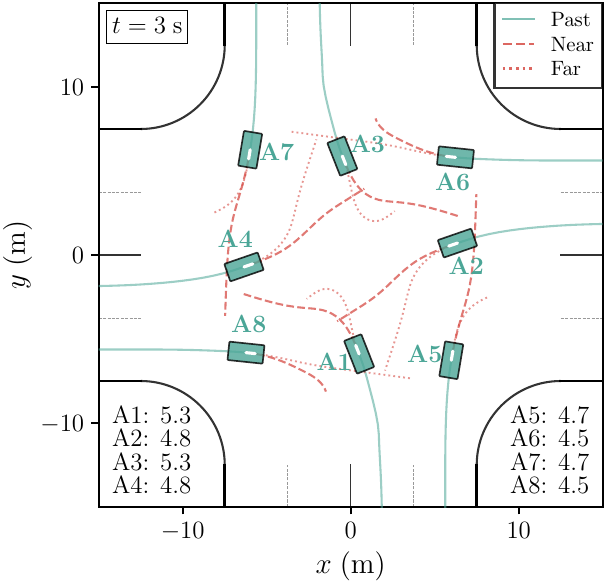} &
\includegraphics[width=0.235\textwidth]{figs/B/configB_4.0s.pdf} &
\includegraphics[width=0.235\textwidth]{figs/B/configB_5.0s.pdf} &
\includegraphics[width=0.235\textwidth]{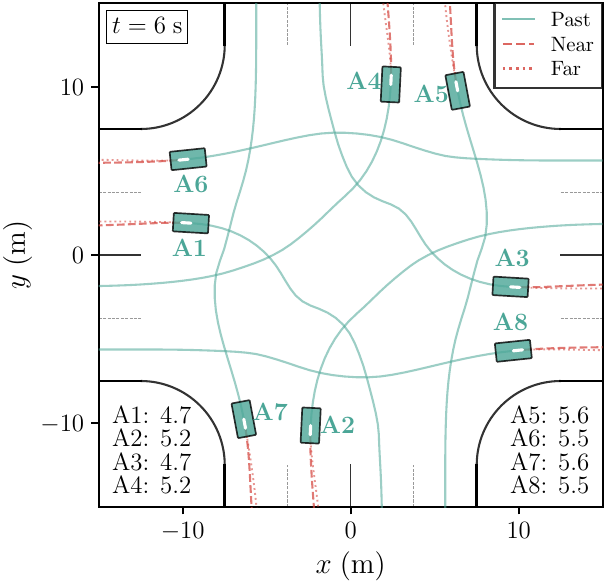}\\
\raisebox{0.11\textwidth}{\rotatebox{90}{\small all $k{=}1$}} &
\includegraphics[width=0.235\textwidth]{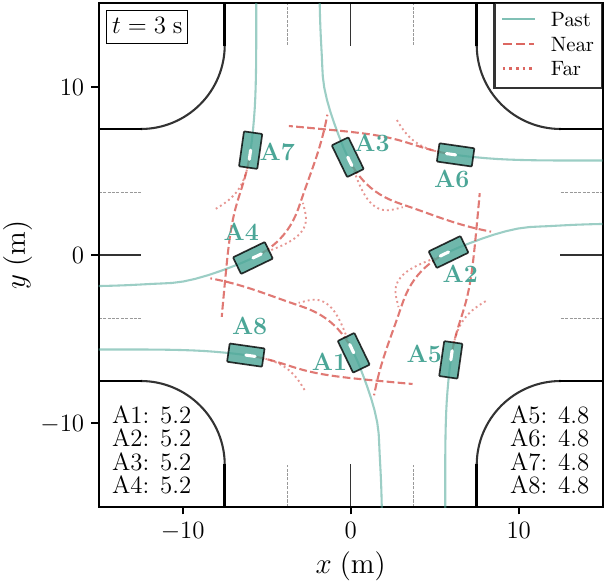} &
\includegraphics[width=0.235\textwidth]{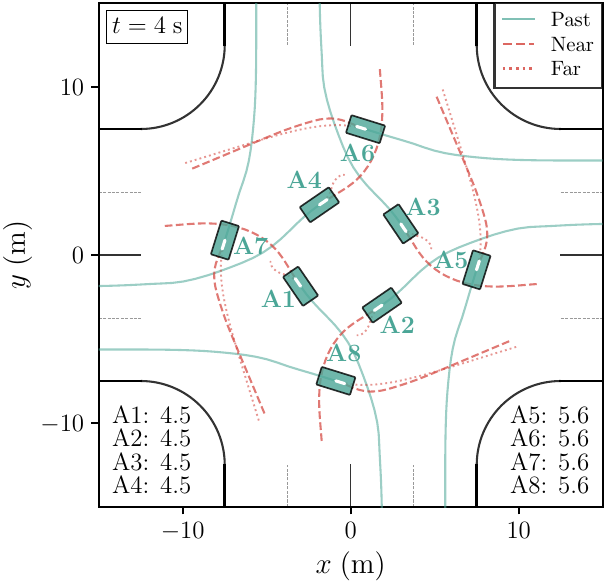} &
\includegraphics[width=0.235\textwidth]{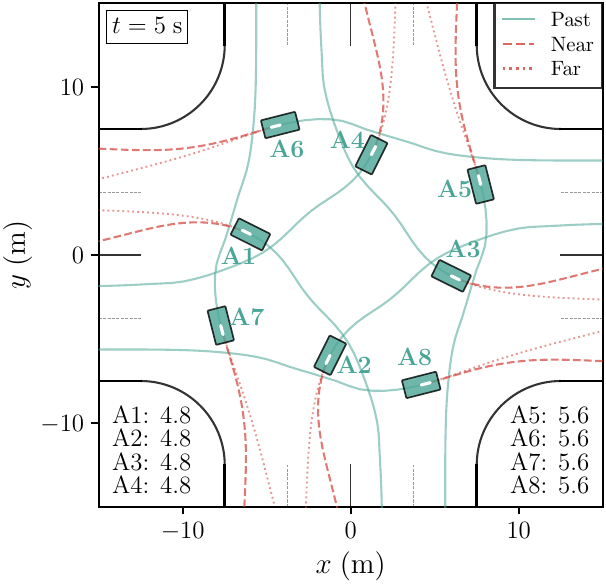} &
\includegraphics[width=0.235\textwidth]{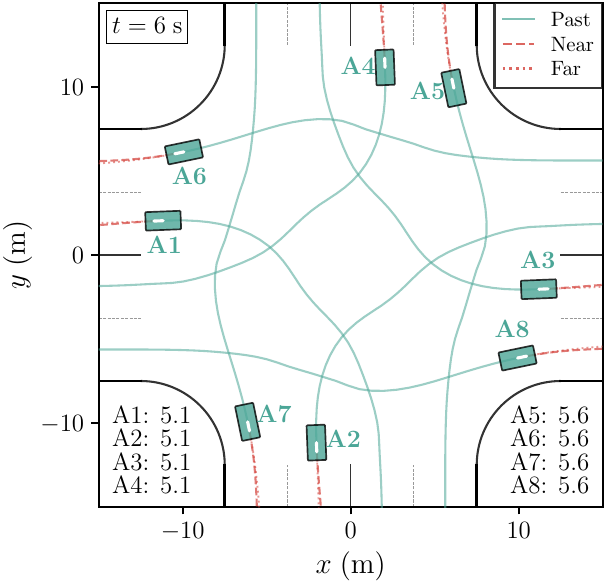}\\
\raisebox{0.11\textwidth}{\rotatebox{90}{\small all $k{=}2$}} &
\includegraphics[width=0.235\textwidth]{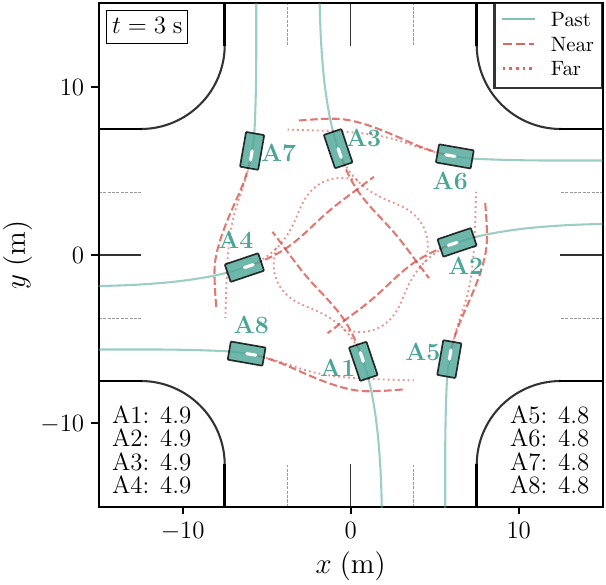} &
\includegraphics[width=0.235\textwidth]{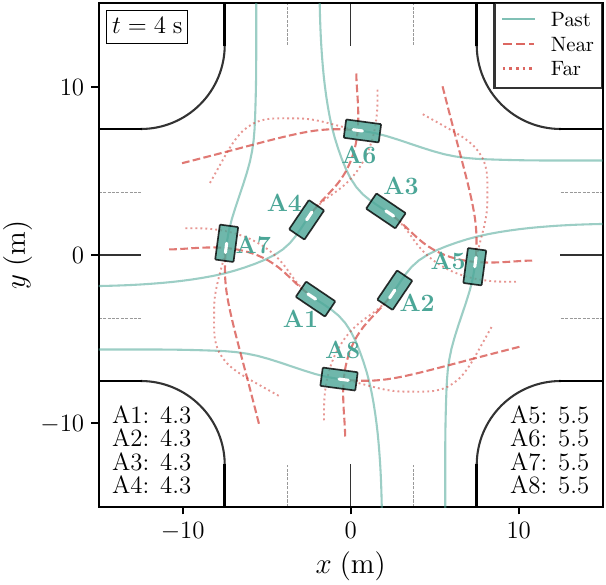} &
\includegraphics[width=0.235\textwidth]{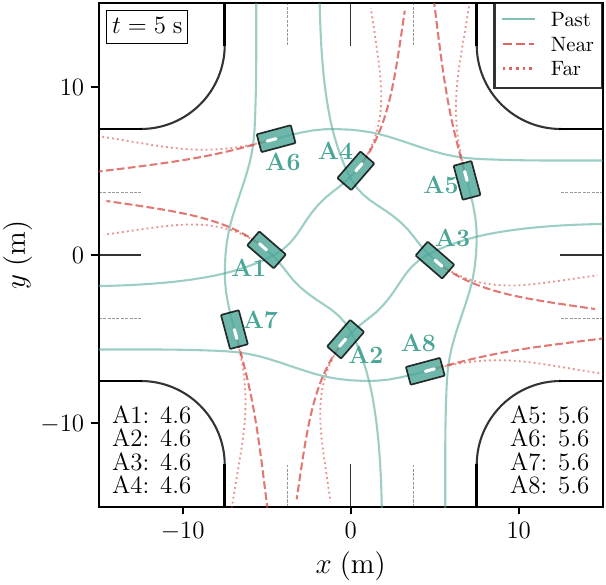} &
\includegraphics[width=0.235\textwidth]{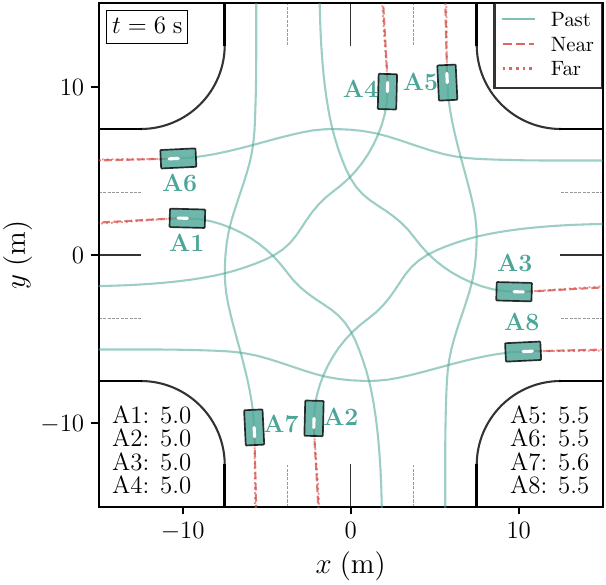}
\end{tabular}
\Description{Sixteen snapshots of the eight-vehicle intersection at
t = 3, 4, 5 and 6 s, one row for each of four level-k rules.}
\caption{Snapshots at $t=3,4,5,6$\,s under the four level-$k$ rules of
Table~\ref{tab:swap}.}\label{sm:fig:snap}
\end{figure}

\begin{figure}[ht]\centering
\includegraphics[width=\textwidth]{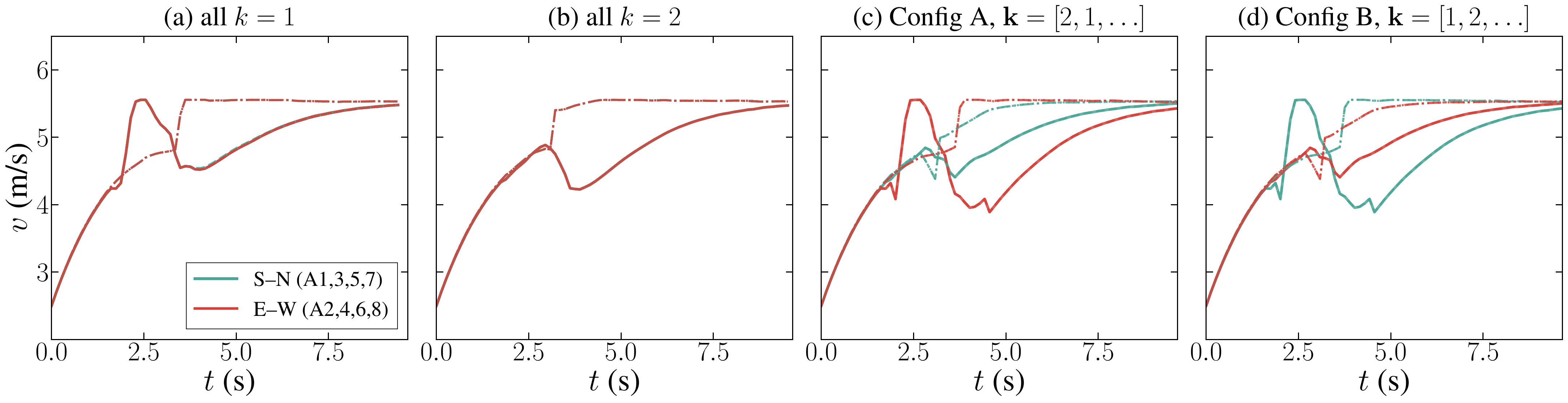}
\Description{Four panels of vehicle speed against time, one for each
level-k rule; south-north vehicles in teal, east-west in red.}
\caption{Velocity profiles under the four level-$k$ rules; teal:
south--north vehicles, red: east--west.  In (a) and (b) the two groups
move identically and the red curves cover the teal ones; in (c) and (d)
the two groups exchange their profiles.}\label{sm:fig:velo}
\end{figure}

\begin{table}[ht]\centering
\caption{Per-vehicle statistics under the four level-$k$ rules.  Exit:
time at which the vehicle is $28$\,m from the centre (s); delay: exit
from the conflict zone minus free-flow time (s); $\bar v$: mean speed
(m/s); $a_{\min}$: strongest deceleration (m/s$^2$).  Bottom rows:
total delay, time at which the last vehicle leaves, minimum distance
between any two vehicles, smallest and median time gap between the two
vehicles of a conflict at its conflict point, and conflict positions.
The order at all sixteen conflict points is the same under every rule.
Shaded, in Configs~A and~B: delay and deceleration of the favoured
(light green) and disfavoured (light red) vehicle of each mirror pair,
as in Table~\ref{tab:swap} of the main text.}\label{sm:tab:stats}
\small\setlength{\tabcolsep}{2.4pt}
\begin{tabular*}{\textwidth}{@{\extracolsep{\fill}}l cccc cccc cccc cccc}\toprule
& \multicolumn{4}{c}{all $k{=}1$} & \multicolumn{4}{c}{all $k{=}2$}
& \multicolumn{4}{c}{Config A $[2,1,\ldots]$} & \multicolumn{4}{c}{Config B $[1,2,\ldots]$}\\
\cmidrule(lr){2-5}\cmidrule(lr){6-9}\cmidrule(lr){10-13}\cmidrule(lr){14-17}
& exit & delay & $\bar v$ & $a_{\min}$ & exit & delay & $\bar v$ & $a_{\min}$
& exit & delay & $\bar v$ & $a_{\min}$ & exit & delay & $\bar v$ & $a_{\min}$\\\midrule
A1 (S--N, turn)     & 9.25 & 0.90 & 4.80 & $-2.47$ & 9.52 & 1.17 & 4.66 & $-1.54$ & 9.38 & \cellcolor{snblue}1.03 & 4.76 & \cellcolor{snblue}$-1.51$ & 9.65 & \cellcolor{eworange}1.25 & 4.59 & \cellcolor{eworange}$-2.73$\\
A2 (E--W, turn)     & 9.25 & 0.90 & 4.80 & $-2.47$ & 9.52 & 1.17 & 4.66 & $-1.54$ & 9.65 & \cellcolor{eworange}1.25 & 4.59 & \cellcolor{eworange}$-2.73$ & 9.38 & \cellcolor{snblue}1.03 & 4.76 & \cellcolor{snblue}$-1.51$\\
A3 (S--N, turn)     & 9.25 & 0.90 & 4.80 & $-2.47$ & 9.52 & 1.17 & 4.66 & $-1.54$ & 9.38 & \cellcolor{snblue}1.03 & 4.76 & \cellcolor{snblue}$-1.51$ & 9.65 & \cellcolor{eworange}1.25 & 4.59 & \cellcolor{eworange}$-2.73$\\
A4 (E--W, turn)     & 9.25 & 0.90 & 4.80 & $-2.47$ & 9.52 & 1.17 & 4.66 & $-1.54$ & 9.65 & \cellcolor{eworange}1.25 & 4.59 & \cellcolor{eworange}$-2.73$ & 9.38 & \cellcolor{snblue}1.03 & 4.76 & \cellcolor{snblue}$-1.51$\\
A5 (S--N, straight) & 9.38 & 0.65 & 5.00 & $-0.06$ & 9.25 & 0.62 & 5.03 & $-0.08$ & 9.38 & \cellcolor{eworange}0.74 & 4.96 & \cellcolor{eworange}$-1.21$ & 9.38 & \cellcolor{snblue}0.69 & 5.00 & \cellcolor{snblue}$-0.04$\\
A6 (E--W, straight) & 9.38 & 0.65 & 5.00 & $-0.06$ & 9.25 & 0.62 & 5.03 & $-0.08$ & 9.38 & \cellcolor{snblue}0.69 & 5.00 & \cellcolor{snblue}$-0.04$ & 9.38 & \cellcolor{eworange}0.74 & 4.96 & \cellcolor{eworange}$-1.21$\\
A7 (S--N, straight) & 9.38 & 0.65 & 5.00 & $-0.06$ & 9.25 & 0.62 & 5.03 & $-0.08$ & 9.38 & \cellcolor{eworange}0.74 & 4.96 & \cellcolor{eworange}$-1.21$ & 9.38 & \cellcolor{snblue}0.69 & 5.00 & \cellcolor{snblue}$-0.05$\\
A8 (E--W, straight) & 9.38 & 0.65 & 5.00 & $-0.06$ & 9.25 & 0.62 & 5.03 & $-0.08$ & 9.38 & \cellcolor{snblue}0.69 & 4.99 & \cellcolor{snblue}$-0.07$ & 9.38 & \cellcolor{eworange}0.74 & 4.96 & \cellcolor{eworange}$-1.21$\\\midrule
total delay (s)          & \multicolumn{4}{c}{6.19} & \multicolumn{4}{c}{7.14} & \multicolumn{4}{c}{7.41} & \multicolumn{4}{c}{7.41}\\
last exit $T$ (s)        & \multicolumn{4}{c}{9.38} & \multicolumn{4}{c}{9.52} & \multicolumn{4}{c}{9.65} & \multicolumn{4}{c}{9.65}\\
$d_{\min}$ (m)           & \multicolumn{4}{c}{3.75} & \multicolumn{4}{c}{3.59} & \multicolumn{4}{c}{3.65} & \multicolumn{4}{c}{3.65}\\
conflict gap, min / median (s) & \multicolumn{4}{c}{0.67 / 1.34} & \multicolumn{4}{c}{0.94 / 1.41} & \multicolumn{4}{c}{0.80 / 1.47} & \multicolumn{4}{c}{0.80 / 1.47}\\
$\pos_C$ of every vehicle & \multicolumn{4}{c}{2} & \multicolumn{4}{c}{2} & \multicolumn{4}{c}{2} & \multicolumn{4}{c}{2}\\
\bottomrule\end{tabular*}
\end{table}

\paragraph{What the four runs show.}  Table~\ref{sm:tab:stats}
collects the numbers behind Figures~\ref{sm:fig:snap}
and~\ref{sm:fig:velo}.  Four observations stand out.

\emph{The order is fixed by the geometry, not by the rule.}  Under all
four rules every vehicle passes first at two of its four conflicts, and
the order at each conflict point is the same.  The smallest time gap
between the two vehicles of a conflict is $0.67$--$0.94$\,s, so the
planner never meets a conflict at which both vehicles arrive together.
In the language of the game, the rules act on profiles without ties,
where Equation~\eqref{eq:pos} leaves the protocol nothing to decide.
This is the empirical counterpart of the observation in
Section~\ref{sec:illustration} of the main text that the realised
precedence is cyclic and hence not induced by any ranking.

\emph{Equal conflict positions do not mean equal delays.}  Every vehicle
has $\pos_C=2$, yet under every rule the turners wait longer than the
straights, by a factor between $1.4$ and $1.9$, and do almost all of
the braking: with a common level the straights barely decelerate
($a_{\min}\ge-0.08$\,m/s$^2$).  The first-order reading of
Example~\ref{ex:intersection}, delay proportional to $\pos_C$, counts
how many vehicles one lets through, not how sharply one must slow down
to do so.

\emph{A common level is the cheapest and the most even.}  With every
vehicle at level~$1$ the total delay is $6.2$\,s, the lowest of the
four, and the delays are equal within each type.  Raising every
vehicle to level~$2$ makes the turners brake less sharply
($-1.54$ instead of $-2.47$\,m/s$^2$) but wait longer ($1.17$ instead
of $0.90$\,s): deeper reasoning buys smoother motion with time.
Giving one axis the higher level costs the most, $7.4$\,s.

\emph{Favouring an axis moves the burden across vehicle types as well
as across axes.}  In Config~A the south--north turners gain
($1.03$ instead of $1.25$\,s) and brake less, but the south--north
straights now brake ($-1.21$\,m/s$^2$) and wait slightly longer
($0.74$ instead of $0.69$\,s), while the east--west turners carry the
strongest deceleration of all runs ($-2.73$\,m/s$^2$).  Config~B is the
mirror image.  A priority rule therefore decides who pays along more
than one dimension at once, which is the physical face of the
allocative reading of the game: what one group gains, another gives
up, and in this layout the total is not conserved: it is smallest with
every vehicle at level~$1$ and largest for the two asymmetric rules.

\section{Who Pays under Learning}\label{sm:learning}

This section documents the experiments summarised in the paragraph
``Who pays under learning'' of Section~\ref{sec:ties}.  They are
numerical observations on the graphs listed below, not a general law.

\paragraph{Learning rule and stationary law.}  At each step an agent,
chosen uniformly at random, revises its level to $x$ with probability
proportional to $\exp\big(\theta\,u_i(x,s_{-i})\big)$, where
$u_i=-\pos_C(i,\cdot)$ under a total order $\prec$ of the agents, or
the expected payoff under a fair coin on every tie.  For each graph,
$K$, $\theta$ and protocol we compute the stationary law $\pi$ of this
chain on all $K^N$ profiles exactly, without sampling (power iteration
to a change below $10^{-16}$, with GMRES as fallback); the largest
residual $\max_s|(\pi P)(s)-\pi(s)|$ over all runs is $2.2\times10^{-16}$.

\paragraph{Local entropy production.}  Let $s,t$ differ only in the
level of agent~$i$, and let $q=\pi(s)P(s,t)$ and $q'=\pi(t)P(t,s)$ be the
stationary flows in the two directions.  The pair contributes
$(q-q')\log(q/q')\ge0$ to the entropy production, and we assign half of
it to each endpoint.  Dividing the total assigned to $s$ by $\pi(s)$
gives the local rate $r_i(s)$, so that $\sum_s\pi(s)r_i(s)=\sigma_i$ is
the entropy production of $i$'s revisions.  It vanishes in every
potential game, whose learning chain is reversible.

\paragraph{Regression.}  With $n_t(i,s)$ and $n_c(i,s)$ as in
Section~\ref{sm:counting}, we fit, pooling all agents and weighting
each profile by $\pi(s)$,
\[
r_i(s)\ \approx\ a_i+b_t\,n_t(i,s)+b_c\,n_c(i,s),
\]
with an intercept $a_i$ per agent.  This mirrors~\eqref{eq:perplayer}:
$b_c$ is the charge of a tie to one common neighbour and $2b_t$ the
charge to the tied pair together, whose counterparts for the harmonic
energy are $\frac{K-1}6$ and $2\cdot\frac{K-2}{12}$.  The coefficients
are averaged over the protocol orders, as in Theorem~\ref{thm:pattern}:
over all $N!$ orders for $N\le6$, and otherwise over a fixed random
sample that contains the index order ($200$ orders for $N=7$; $300$ for
$N=8$, $K\le3$; $100$ for $N=8$, $K=4$).  As a robustness check the
regression is repeated with indicators of the agent's own level,
$\mathbf 1[s_i=v]$, $v=1,\dots,K-1$, added.

\paragraph{Self-test.}  Replacing $r_i$ by $H_i$ and $\pi$ by the uniform
law, the order-averaged coefficients reproduce
$b_t=\frac{K-2}{12}$ and $b_c=\frac{K-1}6$ to machine precision on the
bull, $W_5$ and $C_4$ for $K=2,3,4$, as Theorem~\ref{thm:pattern}
requires; and $\sum_s\pi(s)r_i(s)$ agrees with an independent
computation of $\sigma_i$ to $10^{-12}$.  The sweep does not start
unless both checks pass.

\paragraph{The attribution of a move.}  $H_i(s)$ charges each move to its
lower endpoint, whereas $r_i$ splits each edge evenly between its
endpoints.  The tie-pattern law is the same under both conventions.  Let
$R$ reflect the levels, $(Rs)_j=K-1-s_j$, and let $\prec^{\rm rev}$ be
the reversed order.  The neighbours served before $i$ at $Rs$ under
$\prec^{\rm rev}$ are exactly those served after $i$ at $s$ under
$\prec$, so $u_i(Rs)=-d_i-u_i(s)$.  Hence the upward move
$(i,s\to s')$ under $\prec$ and the upward move $(i,Rs'\to Rs)$ under
$\prec^{\rm rev}$ have the same flow and the same jump, hence the same
harmonic flow (Proposition~\ref{prop:hflow}), and the lower endpoint
$Rs'$ of the second is the image of the upper endpoint $s'$ of the
first.  Since $R$ preserves the tie pattern and the uniform law of the
levels, and reversal preserves the uniform law of the orders, charging
every move to its upper endpoint gives the same $\E[\bar H_i\mid\tau]$
as charging it to its lower endpoint; so does every split between the
two, in particular the even one.

\paragraph{Graphs and parameters.}  The intersection of
Example~\ref{ex:intersection}; $P_4$, $P_5$, $C_4$, $S_4$, $S_5$, $K_4$,
the bull, the paw and the wheel $W_5$; $20$ connected Erd\H{o}s--R\'enyi
graphs with $N=6$ ($p=0.5$) and $10$ with $N=7$ ($p=0.45$), all with
$K\in\{2,3,4\}$; and $6$ connected Erd\H{o}s--R\'enyi graphs with $N=8$
($p=0.45$), with $K=3$.  This gives $46$ graphs for $K=3$ and $40$ for
$K=2,4$.  In every case $\theta\in\{\frac12,1,2,4,8\}$.

\paragraph{Criterion.}  We count a graph as one where the third party
pays if $b_c>0$ and $b_c>2b_t$.  An earlier version of the criterion
required only $b_c>2b_t$; a smoke run on three graphs showed that both
coefficients can be negative, when a tie \emph{lowers} the entropy
production, which would satisfy that version vacuously, and the
criterion was tightened before the full sweep.

\begin{table}[ht]\centering
\caption{Share of graphs in which a tie charges each common neighbour
more than the tied pair together ($b_c>0$ and $b_c>2b_t$), with the
coefficients averaged over protocol orders.  Left: the regression above;
right: with the agent's own level added as a control.}\label{sm:tab:learning}
\small
\begin{tabular}{lccccc@{\qquad}ccccc}\toprule
& \multicolumn{5}{c}{entropy production} & \multicolumn{5}{c}{own level controlled}\\
\cmidrule(lr){2-6}\cmidrule(lr){7-11}
$\theta$ & $\frac12$ & $1$ & $2$ & $4$ & $8$ & $\frac12$ & $1$ & $2$ & $4$ & $8$\\\midrule
$K=2$ & $1.00$ & $0.30$ & $0.05$ & $0.00$ & $0.00$ & $0.90$ & $0.20$ & $0.00$ & $0.00$ & $0.00$\\
$K=3$ & $1.00$ & $0.80$ & $0.17$ & $0.04$ & $0.04$ & $1.00$ & $0.61$ & $0.09$ & $0.04$ & $0.02$\\
$K=4$ & $1.00$ & $0.98$ & $0.35$ & $0.05$ & $0.05$ & $1.00$ & $0.90$ & $0.25$ & $0.05$ & $0.05$\\
\bottomrule\end{tabular}
\end{table}

\paragraph{Observations.}  Table~\ref{sm:tab:learning} shows two
regimes.  For $\theta\le1$ and $K\ge3$, a tie raised the entropy
production of each common neighbour by more than that of the tied pair
together in $80$--$100\%$ of the graphs, the direction of
Theorem~\ref{thm:pattern}.  For $\theta\ge2$ the median of $b_c$ is
negative for every $K$: learning places most ties at the top level,
and there a tie lowers the entropy production of the common neighbours.
The third party then paid more than the pair in at most $35\%$ of the
graphs.  At low rationality the effects are small in absolute terms
(median $b_c$ between $0.001$ and $0.005$ for $\theta=\frac12$), as
expected, since the entropy production itself vanishes as
$\theta\to0$.  On the intersection, whose symmetry leaves little room
for differences between agents, the low-rationality pattern appears only
at $\theta=\frac12$.  Finally, for every graph, $K$ and $\theta$, the
fair coin produced less total entropy than the average over total
orders; at $K=2$ it produced none, since the game with a fair coin is
then an exact potential game (Corollary~\ref{cor:randtie}).

\section{Deterministic versus Randomised Ties under Learning}\label{sm:settle}

For Proposition~\ref{prop:settle} and the paragraph before it we
computed, by exhaustive enumeration, the best-response graph of the
linear game (an edge from $s$ to every profile reached by one agent
moving to one of its best responses) and its recurrent classes, which
contain the stochastically stable states of log-linear learning.
Under the index protocol there is a single recurrent class and it is
the whole profile space: on $P_3$, $C_4$, $S_4$, $K_4$ and the bull
graph for $K=2,3,4$, and on the intersection of
Example~\ref{ex:intersection} for $K=2$ ($256$ profiles) and $K=3$
($6561$ profiles).  In most of these profiles some agent has positive
regret; at full rationality the stationary mean regret per revision is
$0.04$--$0.14$ positions across these graphs for $K=2,3$ ($0.06$ on the
intersection at $K=3$).  With a fair coin, a coin with $p=0.9$, or
independent coins with $p_{ij}$ drawn uniformly from $(0.02,0.98)$,
the only recurrent class is $\{s^\top\}$, with zero regret, as the
proposition states.  The low-rationality expansion~\eqref{eq:entropy}
was checked against the exact stationary law: on $P_3$ at $K=3$ and
$\theta=0.01$, $\sigma_\theta/\theta^2$ is $0.0988$ (index
protocol), $0.0721$ ($p=0.9$) and $0.0247$ (fair coin), equal to
$E_\harm/(NK^{N+1})$ with $E_\harm$ from
Proposition~\ref{prop:tierule} to four digits.

\section{The Simultaneous-Arrival Runs}\label{sm:tiearrival}

The runs of Table~\ref{tab:tie} use the intersection and planner of
Section~\ref{sec:illustration} (inner-lane left turners A1--A4, outer
straights A5--A8, start $18$\,m from the centre at $9$\,km/h), solved
with a faster implementation of the same receding-horizon level-$k$
optimal-control problem.  On the unmodified scene with all vehicles at
level~$1$ it gives total delay $6.15$\,s and $T=9.38$\,s, as in
Table~\ref{tab:swap}, with turners at $0.83$\,s and straights at
$0.70$\,s instead of $0.90$ and $0.65$\,s.  A1 starts $s$ metres
further back, $s\in\{4.9,5.0,5.165,5.3,5.4\}$; at $s=5.165$ it reaches
its conflict point with A8 at the same free-flow time as A8, and every
other pair of conflicting vehicles arrives at least $0.48$\,s apart.
Delay is the time of exit from the $25$\,m box around the centre minus
the free-flow time over the travelled distance.  A run is stopped as a
deadlock when some vehicles stay below $0.05$\,m/s for $40$ planning
steps; this happened once with the tie left unbroken ($s=5.4$) and
once with the tie given to A1 ($s=5.3$), both times with A2 and A3 at
a standstill.  ``To A1'' and ``to A8'' put the favoured vehicle at
level~$2$, so they break the tie through the level-$k$ hierarchy, not
by a separate tie rule.  The planner is deterministic, so the five
offsets play the role of seeds.

\section{Verification Code}\label{sm:code}

The ancillary files of this arXiv record contain, in \texttt{anc/code/}, the script \texttt{verify\_all.py}
(Python~3, standard library plus \texttt{sympy} and \texttt{numpy}), which
checks the closed forms, and the learning experiments of
Section~\ref{sm:learning}.  All checks of \texttt{verify\_all.py} use exact rational arithmetic
(\texttt{fractions.Fraction}) and enumerate every profile and every
total order of the agents, except the check of
Proposition~\ref{prop:tierule}, which solves the least-squares Hodge
projection numerically (\texttt{numpy}); none of them uses the
formulas it checks.

\begin{table}[ht]\centering
\caption{Checks performed by \texttt{verify\_all.py}.}\label{sm:checks}
\small
\begin{tabular}{p{0.38\linewidth}p{0.52\linewidth}}\toprule
statement & check\\\midrule
Theorem~\ref{thm:pattern}, \eqref{eq:pattern} & $\E[\bar H\mid\tau]$ for every tie
pattern on $P_3$, $C_4$, $S_4$, $K_4$ and the bull graph, $K=2,3,4$,
against the law\\
Corollary~\ref{cor:charge} & $\E[\bar H_i]=d_i(K^2-1)/(12K)$ agent by agent on $P_3$,
$S_4$ and the bull graph, $K=2,3,4$\\
Example~\ref{ex:path}, Table~\ref{tab:path} & conditional energies on the path, $K=2,3$\\
Remark~\ref{rem:fixed} & conditional energies on the path, $K=3$, per
agent: order $j<i<k$ (not affine; third party unaffected) and order
with $i$ first (affine; third party charged $\frac23$ for the ends' tie)\\
Proposition~\ref{prop:tierule} & least-squares Hodge projection with random
tie probabilities on $C_4$, $S_4$ and the triangle, $K=2,3,4$, against
\eqref{eq:tierule} (floating point, error below $10^{-9}$)\\
Corollary~\ref{cor:randtie} and Remark~\ref{rem:variance} & harmonic energy with averaged payoffs
against the average over orders: ratio $(K-2)/(K+1)$ and protocol
variance $3/(K+1)$ on $P_3$, $C_4$, $K_4$ and the bull graph,
$K=2,3,4$\\
Step (3), Claims~\ref{sm:E2}--\ref{sm:sums} & symbolic verification of
the identities and of all six constants for general $K$\\
Section~\ref{sm:cyclic} & the cyclic-protocol counterexample, by
enumeration\\
\bottomrule\end{tabular}
\end{table}

\noindent Running \texttt{python3 verify\_all.py} prints one line per
check and ends with \texttt{ALL CHECKS PASSED}; it takes about twenty seconds
on a laptop.  The figures of the main text were produced from separate
exhaustive enumerations; the planner used for Section~\ref{sec:illustration} is described there, and
the videos in \texttt{anc/videos/} show all four rules of Figure~\ref{sm:fig:snap}.

\paragraph{Learning experiments.}  \texttt{hl\_core.py} builds the game,
the harmonic flow and the learning chain and solves the stationary law;
\texttt{tests.py} checks it against \texttt{verify\_all.py} and the closed
forms (the harmonic flow profile by profile, both energies under total
orders and under a fair coin, and zero entropy production for an exact
potential game); \texttt{tie\_charge.py} runs the self-test of
Section~\ref{sm:learning}, the sweep and the analysis
(\texttt{python3 tie\_charge.py}, under an hour on a multi-core workstation; it
writes Table~\ref{sm:tab:learning}, rounded, to
\texttt{results\_tie/summary\_tie.txt}).  Dependencies: \texttt{numpy},
\texttt{scipy}, \texttt{pandas}.


\fi


\end{document}